\documentclass[11pt,a4paper,onecolumn]{article}

\usepackage[T1]{fontenc}
\usepackage[utf8]{inputenc}

\usepackage{amsmath}
\usepackage{amssymb}
\usepackage{graphicx}
\usepackage{color}
\usepackage{array}
\usepackage{multicol,multirow}
\usepackage{siunitx}
\usepackage[percent]{overpic}
\usepackage{tikz}
\usepackage[square,sort,comma,numbers]{natbib}
\usepackage[hidelinks]{hyperref}
\usepackage{lmodern}

\graphicspath{{figures/}}
\newcommand{\pressure}      {p}
\newcommand{\temperature}   {T}
\newcommand{\velocity}      {U}

\newcommand{\raverage}[1]   {\overline{#1}}
\newcommand{\total}[1]      {#1_{t}}

\newcommand{\Mach}          {\textit{Ma}}
\newcommand{\Reynolds}      {\textit{Re}}
\newcommand{\Prandtl}       {\textit{Pr}}

\title{
A computational test case for
shock-induced boundary-layer separation
}

\author{
Miguel Ch\'avez-M\'odena$^{1,2}$,
Alessandro Colombo$^{3}$,\\
Francesco Carlo Massa$^{3,*}$,
Gonzalo Rubio$^{1,2}$,
Eusebio Valero$^{1,2}$
\\[1.5em]
\small $^{1}$ ETSIAE-UPM, School of Aeronautics,\\
\small Universidad Polit\'ecnica de Madrid, Madrid, Spain
\\[0.5em]
\small $^{2}$ Center for Computational Simulation,\\
\small Universidad Polit\'ecnica de Madrid, Madrid, Spain
\\[0.5em]
\small $^{3}$ Department of Engineering and Applied Sciences,\\
\small Universit\`a degli Studi di Bergamo, Bergamo, Italy
\\[0.8em]
\small $^{*}$ Corresponding author
}

\date{}

\begin{document}

\maketitle

\begin{abstract}

A new fully computational configuration for the investigation of shock-induced turbulent boundary-layer separation is introduced and characterised through scale-resolving Discontinuous Galerkin simulations.
The configuration consists of a planar transonic bump 
geometry designed from the outset for numerical investigations, avoiding 
the limitations typically associated with experimentally derived benchmark 
cases.
Transition to turbulence is promoted through a physical mechanism 
provided by a small upstream rounded step, without artificial tripping or prescribed turbulent inflow conditions.
The flow is characterised by a freestream Mach number of $Ma = 0.840$ and a chord-based Reynolds number of $Re_C = 4 \times 10^5$. 
Two independent high-order solvers, HORSES3D and MIGALE, both operating within the Implicit Large Eddy Simulation (ILES) framework, are employed to provide the first numerical characterisation of the proposed test case.
Results are obtained at polynomial degrees $P = 2$--$4$ for HORSES3D and 
$P = 1$--$3$ for MIGALE, enabling an assessment of the sensitivity of the computed quantities to polynomial degree.
Good agreement between the two solvers is demonstrated for mean surface quantities and mean velocity profiles over the investigated flow region.
The proposed configuration is intended as a reproducible computational test case suitable for scale-resolving simulations, code-to-code comparisons, and turbulence model assessment.

\end{abstract}

\section{Introduction}
Shock-wave/turbulent-boundary-layer interactions are commonly encountered in aeronautical and turbomachinery applications. When the adverse pressure gradient imposed by the shock is sufficiently strong, the turbulent boundary layer may separate, with important consequences in terms of drag increase, efficiency loss, and reduction of operating margins.
The prediction of this phenomenon remains a demanding task for computational fluid dynamics.
The flow is indeed governed by the coupled action of compressibility, turbulence, strong pressure gradients, and large-scale separation, which produces a broad range of interacting spatial and temporal scales.
For this reason, shock-induced turbulent separation is still a difficult configuration for current turbulence modelling approaches, especially when the separation bubble and the shock/boundary-layer interaction have a dominant effect on the mean flow field.

Over the past decades, shock-induced turbulent separation has been investigated through a wide range of experimental and numerical studies.
A classical reference configuration is the Bachalo--Johnson axisymmetric transonic bump~\cite{BachaloJohnson1986}. In this experiment, the flow accelerates over a smooth bump, becomes locally supersonic, and is then recompressed through a shock, which interacts with the turbulent boundary layer and produces separation.
This case has provided important reference data for transonic separated flows and is still playing a significant role in the development and validation of turbulence models~\cite{LoyauEtAl1998,BarakosDrikakis1998,BattenEtAl1999,HasanMcGuirk2001,QuEtAl2023,FagbadeHeinz2024}.
It has also been widely used for scale-resolving simulations~\cite{IyerEtAl2017,SpalartEtAl2017,UzunMalik2019,LvEtAl2021,AgrawalEtAl2024}.

More recently, the Bachalo--Johnson configuration has been revisited in the Sandia Axisymmetric Transonic Bump experiment~\cite{LynchEtAl2019}. The revised experiment was proposed as a CFD validation challenge for transonic shock-induced separated flow, with documented model geometry, inflow conditions, tunnel properties, and experimental data for validation. The release of the challenge has stimulated several experimental and numerical studies~\cite{BereshEtAl2020,LynchEtAl2020,RahmaniWang2022,AgrawalEtAl2023,LynchEtAl2023,ZhangEtAl2024}.

In parallel, shock-induced separation has also been studied in nominally two-dimensional transonic bump configurations. In these cases, the bump profile is generally extruded in the spanwise direction and installed in a channel or in a wall-bounded test section.
Examples are the transonic channel-bump configurations investigated in~\cite{SartorEtAl2015,SunEtAl2020}.
These configurations are useful references for planar shock-wave/turbulent-boundary-layer interactions.

Shock-wave/turbulent-boundary-layer interaction has also been the subject of several experimental and numerical studies in different canonical and application-oriented configurations, as shown for example in~\cite{PirozzoliGrasso2006,PirozzoliBernardini2011,DupontEtAl2019,ZuoEtAl2023,NinniEtAl2023,PassiatoreEtAl2023,CeciEtAl2024,KlinnerEtAl2025,KloseEtAl2025,MunozLopezEtAl2025} and in the references cited therein.

All these configurations provide valuable reference data for shock-induced turbulent separation, but they also reflect the constraints of the experimental set-up in which they were designed.
Axisymmetric bumps, channel bumps, and wind-tunnel configurations may involve confinement effects, side-wall interference, tunnel-wall boundary layers, support systems, or facility-dependent boundary conditions.
In addition, the numerical reproduction of experimental set-ups often requires choices on transition triggering, inflow turbulence, wall treatment, or geometrical details that can complicate mesh generation and introduce solver-dependent choices.
These aspects are not limitations of the experiments themselves, but they may introduce additional degrees of freedom in numerical studies and make systematic comparisons between different scale-resolving methods more difficult.

These considerations motivate the definition of computational test cases specifically designed for scale-resolving simulations of shock-induced turbulent separation.
Such cases should retain the essential physics observed in reference experiments, while reducing unnecessary modelling choices and numerical ambiguities.
They should also have a simple and reproducible definition, allow the natural development of the turbulent boundary layer, and remain compatible with large three-dimensional domains, high-order discretizations, and large-scale computations.

The present work addresses this need by introducing a fully computational configuration inspired by the Bachalo--Johnson bump and its later revision.
The original axisymmetric geometry is reformulated as a nominally two-dimensional spanwise-extruded profile in an external-flow arrangement, avoiding both the axisymmetric mean topology of the original bump and the confinement effects typical of channel-bump experiments.
In addition, the set-up combines simple boundary conditions with a smooth geometrical definition, which facilitates a robust numerical discretization, and allows the turbulent boundary layer to develop naturally, without artificial tripping or prescribed inflow turbulence.
In this way, the proposed case preserves the main flow mechanism of interest while reducing several numerical ambiguities associated with the direct numerical reproduction of experimental configurations.
The resulting red test case is part of the test suite of the \emph{RObust simulation Systems exploiting AI-based turbulence models and high-fidelity algorithmS} (ROSAS) project~\cite{ROSAS:CORDIS}, which aims to improve the efficiency and reliability of Computational Fluid Dynamics (CFD) simulations by integrating high-fidelity numerical methods with AI/ML-enhanced algorithms and turbulence models.

The main objective of the paper is therefore to define this set-up as a reproducible computational test case for shock-induced turbulent boundary-layer separation, intended for scale-resolving simulations, code-to-code comparisons, and future turbulence-model assessment.
To support its definition, red two independent high-order DG solvers with different numerical features are employed.
The resulting simulations are used to provide the first numerical characterization of the proposed test case and to assess its reproducibility across independent numerical implementations.
However, the present computations are not performed at a resolution sufficient to provide DNS-quality data.
They should therefore be regarded as a numerical characterization of the proposed test case, rather than as benchmark or reference solutions for future comparisons.

The paper is organized as follows. Section~\ref{sec:test_case} presents the proposed test case. The design rationale of the case, with the main modifications introduced with respect to the original Bachalo--Johnson set-up, is discussed in \ref{app:origin}. This includes the choices made for the geometry, the boundary conditions, and the flow conditions. The complete geometrical definition, including the relevant dimensions, is reported in \ref{app:geometry}. Section~\ref{sec:numerical_methods} describes the two high-order DG solvers used for the scale-resolving simulations, together with the computational set-up, the assessment of the sensitivity to polynomial degree, and the convergence of the time-averaged statistics. Section~\ref{sec:results} discusses the numerical results, including instantaneous numerical-schlieren visualizations, time-averaged pressure and skin-friction distributions, mean-velocity profiles, and turbulent-stress profiles. Finally, Section~\ref{sec:conclusions} reports the main conclusions.

\section{Test case definition}
\label{sec:test_case}

The present study considers a new computationally defined shock-wave/turbulent-boundary-layer interaction test case developed for scale-resolving simulations. A detailed description of the design process and rationale that led to its definition is provided in~\ref{app:origin}.

The configuration consists of a planar transonic bump geometry obtained through the spanwise extrusion of a two-dimensional profile.
The profile comprises a sharp leading edge followed by a small rounded backward step, a flat-plate section, a curvilinear bump of chord length $C$, and a downstream flat plate with vertical offset.
The detailed geometric definition is reported in \ref{app:geometry}, while the corresponding geometric parameters are illustrated in Fig.~\ref{fig:geometry} and summarised in Table~\ref{tab:geometry_parameters}.

\begin{figure}[ht]
    \centering
    \includegraphics[width=\textwidth, trim=0 5mm 0 0, clip]{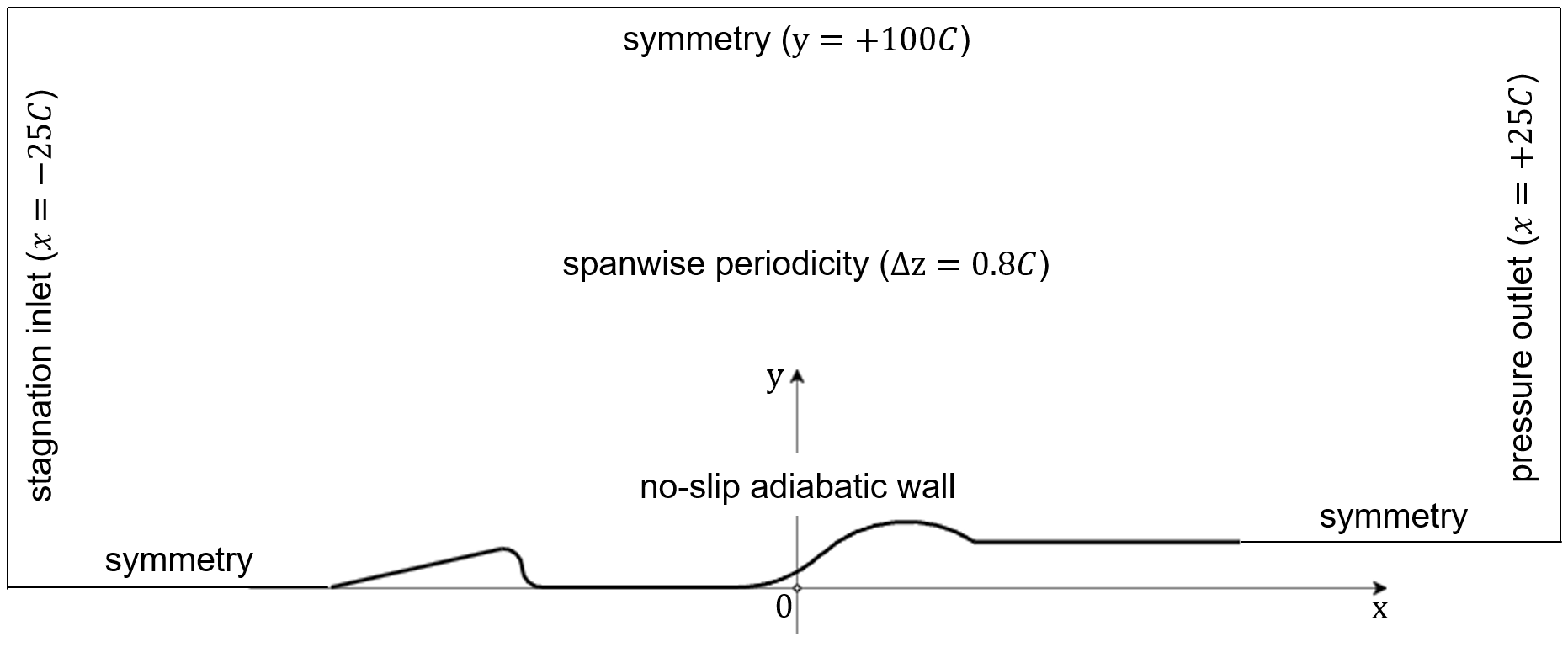}
    \caption{Sketch of the transonic bump configuration together with the prescribed boundary conditions. Boundary locations are reported in terms of the reference chord length $C$. The geometry and the computational domain are not drawn to scale.}
    \label{fig:BC}
\end{figure}

The computational domain extends $25C$ upstream and downstream of the bump.
Laminar stagnation conditions $({\total{\pressure}}_{\infty},{\total{\temperature}}_{\infty})$ are imposed at the inlet boundary, while a static pressure condition $(\pressure_{\infty})$ is prescribed at the outlet.
Periodic boundary conditions are applied in the spanwise direction, whose extent is equal to $0.8C$.
The upper boundary is treated as a symmetry plane and located $100C$ above the wall.
Adiabatic no-slip conditions are prescribed at the solid surfaces.
The body profile is connected to the inlet and outlet boundaries through two horizontal symmetry planes.
A summary of the computational domain and the imposed boundary conditions is reported in Fig.~\ref{fig:BC}.

The Reynolds, Mach and Prandtl numbers are based on the freestream conditions and the bump chord length and are set equal to $\Reynolds_{C}=\num{400000}$, $\Mach=\num{0.840}$ and $\Prandtl=\num{0.71}$, respectively.
The flow and fluid properties are reported in Table~\ref{tab:flow_parameters}.
\begin{table}[t]
\centering
\caption{Flow and fluid properties.}
\label{tab:flow_parameters}
\begin{tabular}{lcc}
\hline
Parameter & Symbol & Value \\
\hline
Static pressure                 & $\pressure_{\infty}$     & \SI{70928}{\pascal} \\
Static temperature              & $\temperature_{\infty}$     & \SI{273.15}{\kelvin} \\
Total pressure                  & ${\total{\pressure}}_{\infty}$ & \SI{112583}{\pascal} \\
Total temperature               & ${\total{\temperature}}_{\infty}$ & \SI{311.70}{\kelvin} \\
Velocity                        & $\velocity_{\infty}$              & \SI{278.33} {\meter\per\second} \\
Dynamic shear viscosity         & $\mu$          & \SI{1.716e-5}{\pascal\second} \\
Thermal conductivity            & $\kappa$       & \SI{2.429e-2}{\watt\per\meter\per\kelvin} \\
Molar mass of dry air           & $M$           & \SI{28.96}{\kilogram\per\kilo\mole} \\
Specific heat ratio             & $\gamma$       & \num{1.4} \\
Reynolds number (chord $C$ based)  & $Re_{C}$       & \num{400000} \\
Mach number                     & $Ma$           & \num{0.840} \\
Prandtl number                  & $Pr$           & \num{0.71} \\
\hline
\end{tabular}
\end{table}

\section{Numerical approaches}
\label{sec:numerical_methods}
\subsection{HORSES3D}
HORSES3D~\cite{Ferrer2023} is a high-order spectral element solver developed
at ETSIAE--UPM. The code implements a discontinuous Galerkin spectral element
method (DGSEM) formulation on curvilinear hexahedral meshes of arbitrary order
and supports energy- and entropy-stable split forms, multiple Riemann solvers,
BR1 viscous discretization, and explicit Runge--Kutta time integration.
HORSES3D is fully parallelized for large-scale computations on CPU and GPU
clusters, achieving near-ideal scalability up to 20{,}000 CPU cores and 256
GPUs. In the present work, the compressible Navier--Stokes equations are
discretized using tensor-product Lagrange polynomials of order $P$,
defined at Gauss--Lobatto nodes, and no explicit turbulence model is employed.
The simulations are therefore conducted within the Implicit Large Eddy
Simulation (ILES) framework, where the effects of unresolved turbulent scales
are implicitly accounted for through the numerical dissipation of the
discretisation, which is particularly well suited to the high-order DG
formulation adopted here \cite{rubio2025can}. A split-form formulation is adopted for the inviscid
terms, combined with Chandrasekar averaging to enhance numerical stability,
while inter-element coupling is handled through a matrix-dissipation Riemann
solver. Viscous fluxes are discretized using the BR1 scheme, and gradients are
computed using conservative variables. Time integration is performed explicitly
using a third-order strong-stability-preserving Runge--Kutta method
(SSPRK33)~\cite{shu1988efficient} with a fixed time step $\Delta t =
8\times10^{-6}$ for $P=4$, advancing the solution in a time-accurate manner.
Shock-capturing is enabled through an artificial-viscosity approach driven by
a Gaussian Mixture Model (GMM)-based sensor described
in~\cite{mateo2025unsupervised}. The sensor operates on a two-dimensional
feature space defined by the normalised pressure gradient magnitude and
velocity divergence, and employs six clusters to identify discontinuities. The
sensor is evaluated every ten time steps and its values are used to locally
modulate additional viscous fluxes of Guermond--Popov type
(see~\cite{mateo2025unsupervised}), with prescribed coefficients $\mu_2 =
\alpha_2 = 8.0\times10^{-2}$, while the baseline contribution remains inactive
($\mu_1=\alpha_1=0$).

\subsection{MIGALE}
MIGALE is a high-order modal discontinuous Galerkin solver~\cite{BassiEtAl2015}.
The method provides high-order accuracy together with favourable dispersion and dissipation properties for scale-resolving simulations of turbulent flows.
These characteristics provide low numerical dissipation on the resolved scales, allowing the inertial range of the turbulent energy cascade to be accurately represented and making the method particularly suitable for ILES.

In the present work, the compressible Navier--Stokes equations are solved in conservative form without the introduction of explicit turbulence models.
The effects of unresolved turbulent scales are therefore implicitly represented through the numerical dissipation of the spatial discretization.
The solver supports unstructured hybrid meshes with curved elements, providing the geometrical flexibility required for realistic configurations.
Viscous fluxes are discretized using the BR2 scheme~\cite{BassiEtAl1997Turbomachinery}, while convective fluxes are evaluated through the exact Riemann solver~\cite{GottliebGroth1988}.
A dedicated shock-capturing strategy is employed to ensure numerical robustness in the presence of strong gradients and shock waves while preserving high-order accuracy in smooth flow regions~\cite{BassiEtAl2009}.
Time integration is performed using the fifth-order linearly implicit Rosenbrock scheme ROD5\_1~\cite{DiMarzo1993}, which enables accurate time advancement for stiff problems arising from compressibility effects and acoustic waves while avoiding Courant-type stability restrictions.
The linear systems associated with the implicit temporal discretization are solved using a GMRES method with Block--Jacobi preconditioning through the PETSc library~\cite{PETScManual2026} and analytical Jacobian evaluation.
An adaptive time-stepping strategy is adopted, automatically adjusting the time increment based on local error estimates~\cite{NoventaEtAl2020,GhidoniEtAl2022}.
This feature improves both robustness and computational efficiency during the long integrations required for the collection of statistically converged turbulence quantities.

\subsection{Computational set up}
\label{sec:setup}
\begin{figure}[h!]
    \centering
    \includegraphics[width=0.49\textwidth]{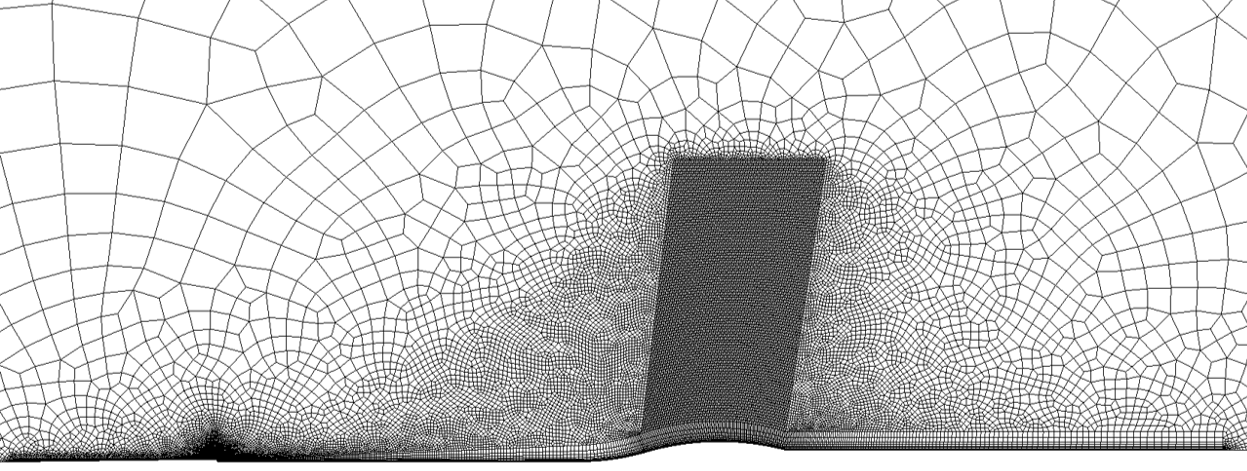}
    \includegraphics[width=0.49\textwidth]{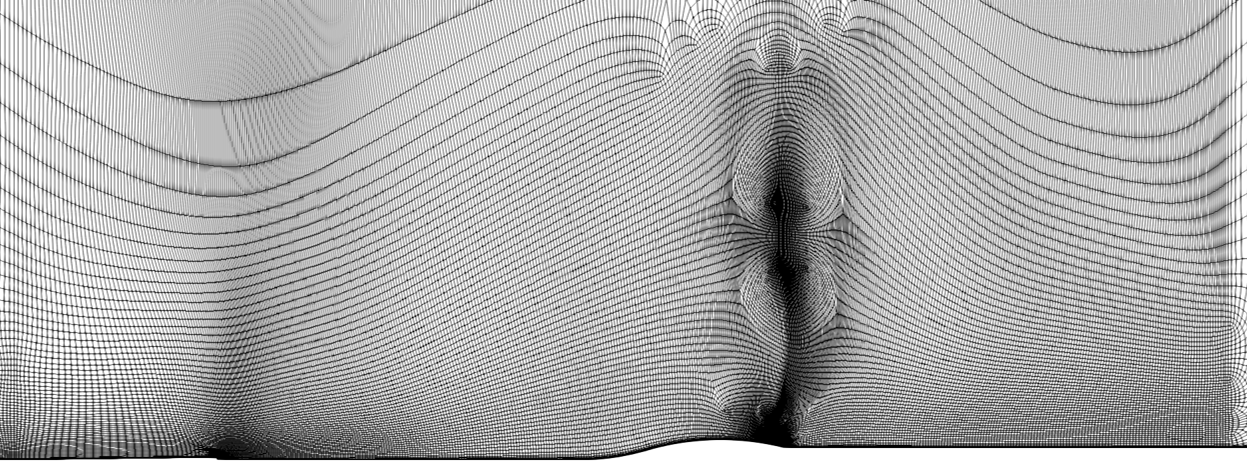}
    \caption{Grid for HORSES3D (left) and MIGALE (right) computation.}
    \label{fig:Grids}
\end{figure}

In the present study two independent unstructured meshes are used,
one for each solver (see Fig.~\ref{fig:Grids}).
The use of independent meshes provides an additional assessment of cross-code consistency, reducing the likelihood that agreement between the solutions is associated with mesh-specific numerical features.
Both meshes use hexahedral curved elements to conform to the bump geometry, with particular refinement in the near-wall region to resolve the dominant turbulent structures associated with boundary-layer separation and reattachment.
The number of elements, $N$, and Degrees of Freedom per equation ($\text{DOF}=N(P+1)^3$ and $\text{DOF}=N\binom{P+3}{3}$ for HORSES3D and MIGALE, respectively) of each mesh are summarised in Table~\ref{tab:meshes}, where $P$ is the polynomial order in the each element.
\begin{table}[h!]
\centering
\caption{Number of elements, $N$, and degrees of Freedom per equation ($\text{DOF}=N(P+1)^3$ and $\text{DOF}=N\binom{P+3}{3}$) for HORSES3D and MIGALE meshes.}
\label{tab:meshes}
\begin{tabular}{llrr}
\hline
                &       & HORSES3D                  & MIGALE \\
\hline
\multicolumn{2}{c}{Elements ($N$)} & ${\sim}1.7 \times 10^6$ & ${\sim}4.9 \times 10^6$ \\
\hline
\multirow{4}{*}{DOF/eq} & $P = 1$ & \multicolumn{1}{c}{---} & ${\sim}19.5  \times 10^6$ \\
                        & $P = 2$ & ${\sim}46  \times 10^6$ & ${\sim}48.9\times 10^6$ \\
                        & $P = 3$ & ${\sim}109 \times 10^6$ & ${\sim}97.7 \times 10^6$ \\
                        & $P = 4$ & ${\sim}212 \times 10^6$ & \multicolumn{1}{c}{---} \\
\hline
\end{tabular}
\end{table}

\begin{figure}[h!]
    \centering
        \centering
        \includegraphics[width=1\linewidth]{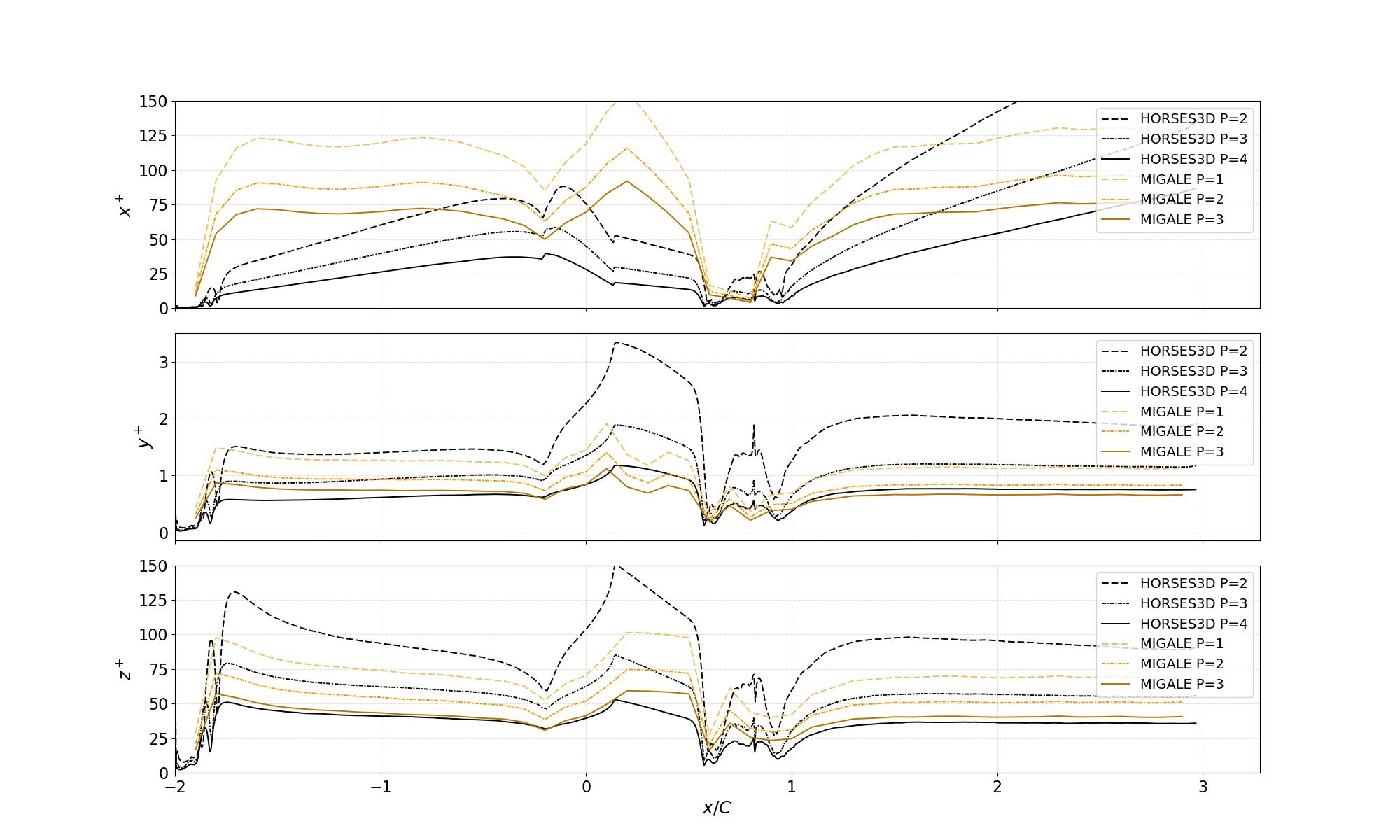}
    \caption{Wall-unit resolution along the bump surface as a function of streamwise position $x/C$ for the HORSES3D mesh at polynomial degrees $P = 2$, $P = 3$, and $P = 4$, and for the MIGALE mesh at $P = 1$, $P = 2$, and $P = 3$.}
    \label{fig:wall_units}
\end{figure}

Since the two solvers employ meshes with different element numbers, the
polynomial degree required to achieve a comparable near-wall resolution
differs between them, with the closest overall near-wall resolutions obtained at $P = 4$ for HORSES3D and at $P = 3$ for MIGALE.
The near-wall resolution of both meshes is assessed in terms of wall units along the bump surface and is reported in Fig.~\ref{fig:wall_units} for the streamwise ($x^+$), wall-normal ($y^+$) and spanwise ($z^+$) directions, showing results for $P = 2$, $P = 3$ and $P = 4$ for HORSES3D and for $P = 1$, $P = 2$ and $P = 3$ for MIGALE.

For the HORSES3D mesh, the wall-normal resolution satisfies $y^+ < 1$
over the entire bump surface at $P = 3$ and $P = 4$, with values in the
range $y^+ \approx 0.5$--$1.0$ in the shock--boundary layer interaction
region. At $P = 2$, $y^+$ remains below unity in the interaction region
but reaches values approaching 2 in the upstream flat-plate region. The
streamwise and spanwise resolutions improve systematically with polynomial degree: at $P = 4$, $x^+$ and $z^+$ remain in the range $10$--$50$ in the interaction region, whereas at $P = 2$ both quantities reach values up to approximately 130 upstream and exceed 150 in the downstream flat-plate region.

For the MIGALE mesh, the wall-normal resolution satisfies $y^+ < 1$ across all polynomial degrees in the interaction region, with values comparable to those of HORSES3D at $P = 4$.
The streamwise and spanwise resolutions also improve with polynomial degree: at $P = 3$, $x^+$ and $z^+$ are in the range $30$--$70$ in the interaction region, while at $P = 1$ values up to approximately 120 are observed in the upstream region.

The main difference between the two discretisations lies in the
streamwise direction. At polynomial degree $P = 3$, the MIGALE
mesh exhibits coarser $x^+$ values than HORSES3D with $P = 4$, particularly in the
upstream and downstream flat-plate regions.
The adopted resolution is consistent with an ILES framework, allowing the representation of the most energetic turbulent structures at a feasible computational cost.
The present spatial resolution is not intended to meet DNS requirements, but to provide a scale-resolving description of the flow suitable for the intended cross-code assessment.
\subsubsection{Sensitivity to polynomial degree}
\begin{figure}[h!]
    \centering
    \includegraphics[width=1\linewidth]{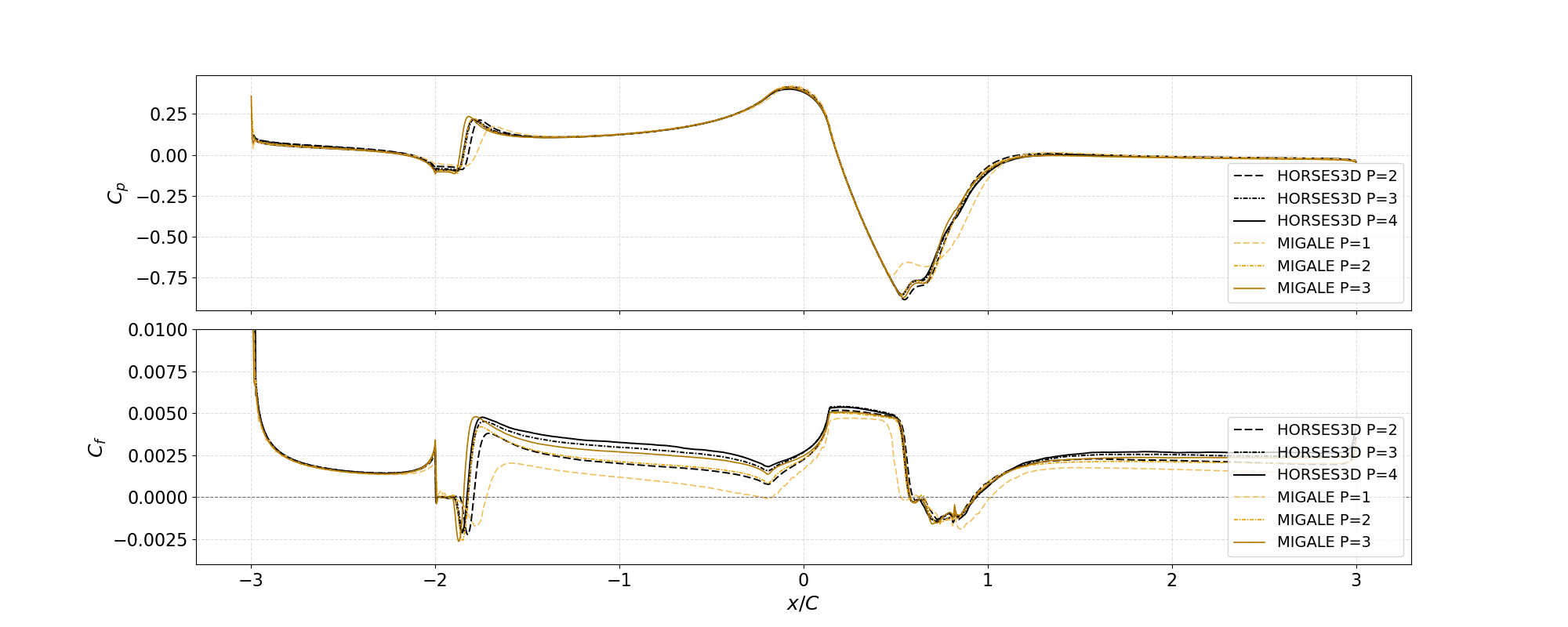}
    \caption{Time-averaged $C_p$ (top) and $C_f$ (bottom) distributions
    along the bump surface for HORSES3D at $P = 2$, $P = 3$, and $P = 4$,
    and for MIGALE at $P = 1$, $P = 2$, and $P = 3$.}
    \label{fig:Cp_Cf_p_comparison}
\end{figure}

The sensitivity of the solution to the polynomial degree is assessed by
comparing the time-averaged pressure coefficient $C_p = (\raverage{p} - p_\infty) /
(\frac{1}{2} \rho_\infty U_\infty^2)$ and skin-friction coefficient
$C_f = \raverage{\tau}_w / (\frac{1}{2} \rho_\infty U_\infty^2)$ distributions
obtained with HORSES3D at $P = 2$, $P = 3$, and $P = 4$, and with
MIGALE at $P = 1$, $P = 2$, and $P = 3$, as shown in
Fig.~\ref{fig:Cp_Cf_p_comparison}.

The $C_p$ distributions show good agreement across all polynomial degrees and both solvers over most of the streamwise extent of the domain.
The shock position and pressure recovery after reattachment are consistently captured at $P = 3$ and $P = 4$ for HORSES3D and at $P = 2$ and $P = 3$ for MIGALE. At the lowest polynomial degrees, $P = 2$ for HORSES3D and $P = 1$ for MIGALE, small differences are visible in the minimum pressure near the shock foot, indicating a residual sensitivity of the mean pressure field to polynomial degree.

The $C_f$ distribution is more sensitive to polynomial degree.
Upstream of the shock and in the recovery region, the higher polynomial degree solutions of both solvers are in close agreement.
The main differences are observed in the bump region, where the skin-friction level in the attached boundary layer upstream of the shock increases with polynomial degree for both solvers, suggesting an improved representation of the near-wall turbulent structures.
In the separated region, the extent of the separation bubble and the location
of reattachment show a systematic variation with $P$: the lower polynomial degree solutions ($P = 2$ for HORSES3D, $P = 1$ and $P = 2$ for MIGALE) predict a longer separation compared to the higher degree solutions, which show progressively closer predictions.
At $P = 3$ and above, both HORSES3D and MIGALE produce consistent predictions of the reattachment location, indicating a reduced sensitivity of the mean flow topology to polynomial degree.
The results presented in the following section are therefore based on HORSES3D at \(P=4\) and MIGALE at \(P=3\), corresponding to the highest polynomial degrees considered for each solver.

\subsubsection{Statistical convergence}
\label{sec:statistical_convergerce}
\begin{figure}[h!]
    \centering
    \includegraphics[width=0.24\textwidth]{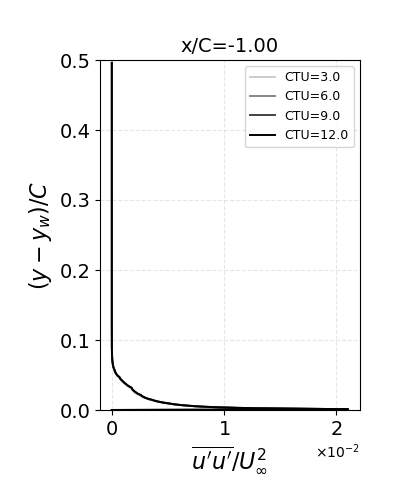}
    \hfill
    \includegraphics[width=0.24\textwidth]{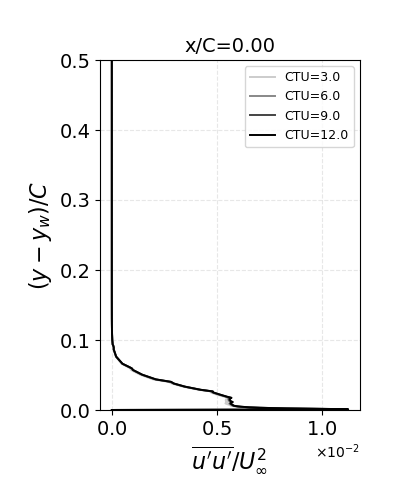}
    \hfill
    \includegraphics[width=0.24\textwidth]{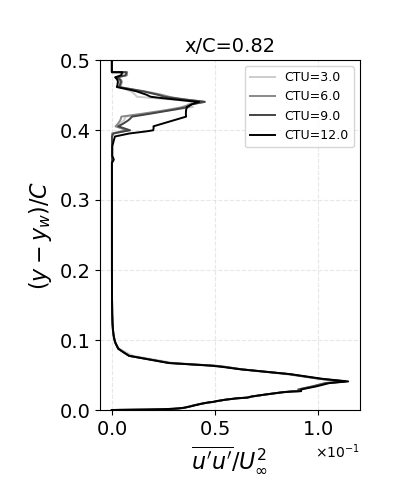}
    \hfill
    \includegraphics[width=0.24\textwidth]{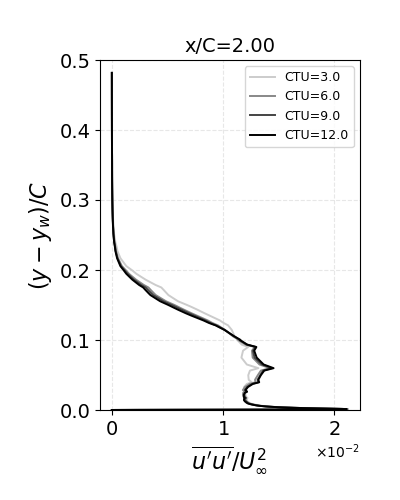}

    \includegraphics[width=0.24\textwidth]{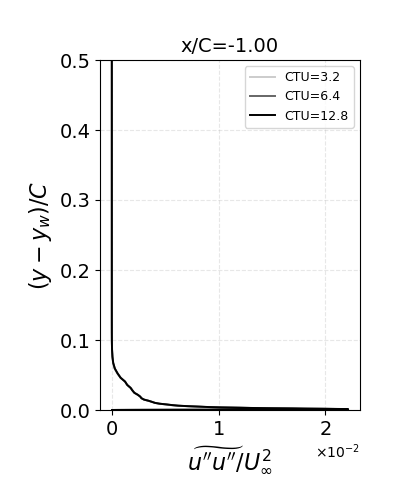}
    \hfill
    \includegraphics[width=0.24\textwidth]{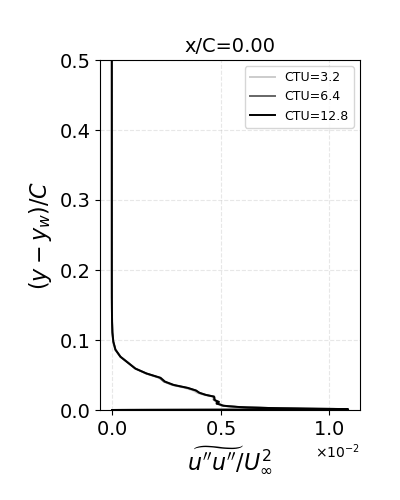}
    \hfill
    \includegraphics[width=0.24\textwidth]{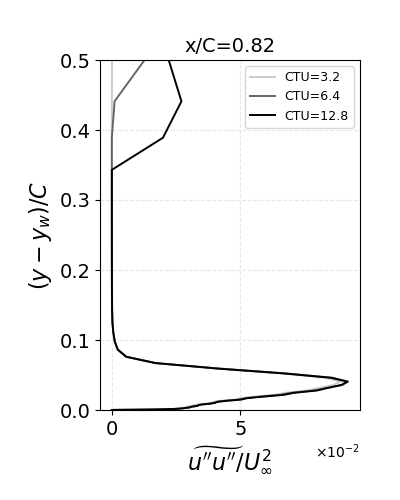}
    \hfill
    \includegraphics[width=0.24\textwidth]{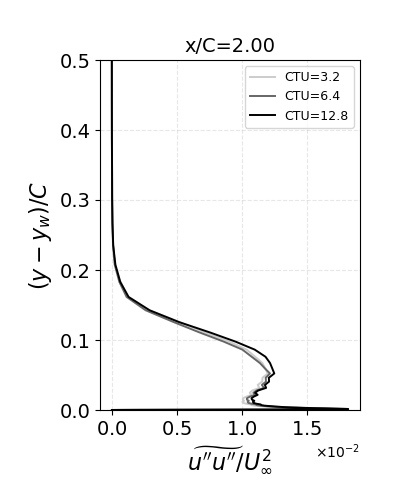}
    \caption{Convergence of the streamwise Reynolds stress with accumulated averaging time, using Reynolds-averaged correlations    
    of Reynolds velocity fluctuations, $\overline{u'u'}/U_\infty^2$, for HORSES3D and Favre-averaged correlations of Favre velocity     
    fluctuations, $\widetilde{u''u''}/U_\infty^2$, for MIGALE,
    shown at streamwise stations $x/C = -1.0$, $0.0$, $0.82$, and $2.0$
    with HORSES3D (top) at $P = 4$ for averaging windows
    of 3, 6, 9, and 12 CTU, and with MIGALE (bottom) at $P = 3$
    for averaging windows of 3.2, 6.4, and 12.8 CTU.}
    \label{fig:rxx_convergence}
\end{figure}

The convergence of turbulence statistics is assessed by monitoring the streamwise Reynolds stress component at four streamwise stations $x/C = -1.0$, $0.0$, $0.82$, and $2.0$, spanning the upstream boundary layer, the shock--boundary layer interaction region, and the downstream recovery zone.
The available statistics differ between the two solvers: HORSES3D provides the Reynolds-averaged correlation of Reynolds velocity fluctuations, $\overline{u'u'}/U_\infty^2$, whereas MIGALE provides the Favre-averaged correlation of Favre velocity fluctuations, $\widetilde{u''u''}/U_\infty^2$.
Both quantities are plotted as a function of $(y - y_w)/C$, where $y_w$ denotes the local wall-normal coordinate of the bump surface.
This difference does not affect the assessment of statistical convergence, since the sensitivity to the averaging window is evaluated independently for each solver using its respective statistical quantity.
No direct quantitative comparison between the two solvers is therefore involved in this analysis.
The duration of the statistical averaging windows is expressed in convective time units (CTU), where one CTU corresponds to the flow passage time over one bump chord length at freestream velocity.
The evolution of these Reynolds stress profiles with the accumulated averaging time is illustrated in Fig.~\ref{fig:rxx_convergence} for HORSES3D at $P = 4$ and for MIGALE at $P = 3$.

For HORSES3D, the profiles exhibit satisfactory convergence for averaging windows exceeding approximately 6--9~CTU, beyond which negligible variation is observed across all monitored stations.
For MIGALE, the CTU = 6.4 and CTU = 12.8 profiles are in close agreement at all streamwise stations, except in the outer region ($(y-y_w)/C > 0.3$) at $x/C = 0.82$, where some residual sensitivity remains. 
Nevertheless, the near-wall peak and the inner-layer profiles show very limited sensitivity to the averaging window, indicating satisfactory statistical convergence in these regions over the considered averaging period.
Accordingly, the convergence behaviour of both solvers provides confidence in the statistical representativeness of the near-wall results over the considered averaging periods.

\section{Results}
\label{sec:results}
The computational results presented in this section focus on the instantaneous flow features, the mean flow quantities, and the turbulence statistics obtained from the scale-resolving simulations using the two independent solvers, HORSES3D and MIGALE, at polynomial degrees $P = 4$ and $P = 3$, respectively.
The comparison between the two solvers provides an assessment of cross-code consistency and supports the reproducibility of the proposed computational test case across different high-order discretization frameworks.

\subsection{Instantaneous flow contours}

\begin{figure*}[ht!]
\centerline{\includegraphics[width=0.9\linewidth]{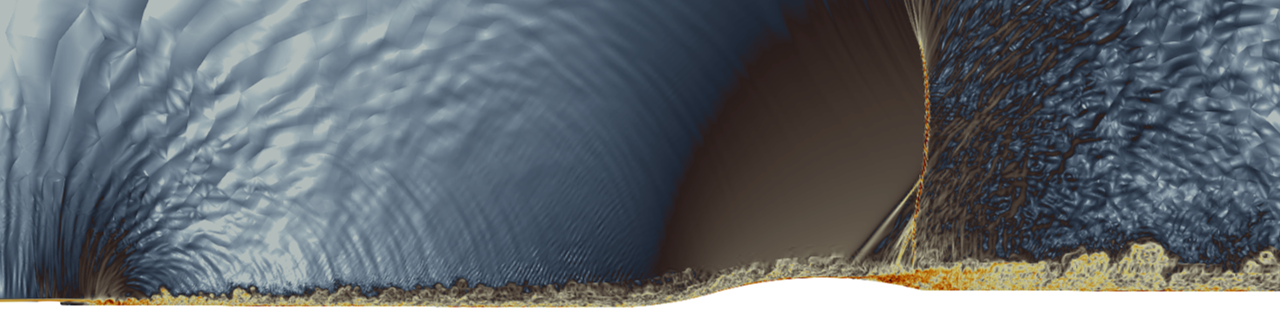}}
\centerline{\includegraphics[width=0.9\linewidth]{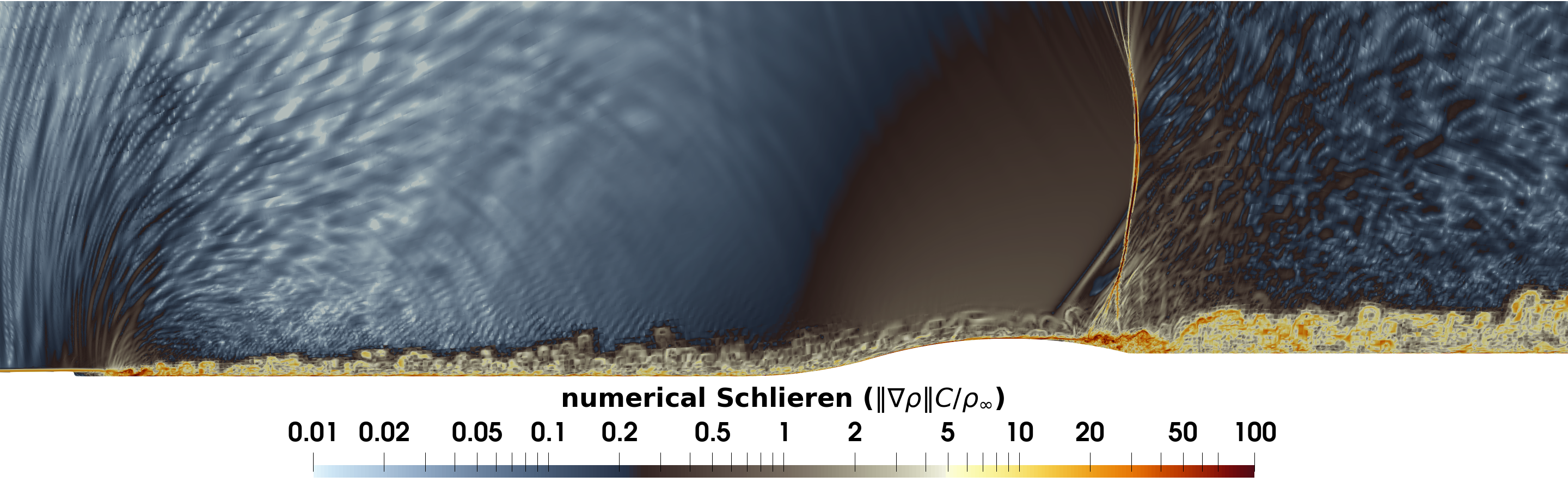}}
\caption{Instantaneous numerical Schlieren at the mid-span plane obtained with HORSES3D at
$P = 4$ (top) and MIGALE at $P = 3$ (bottom).}
\label{fig:num_schlieren}
\end{figure*}

The numerical Schlieren fields, $\|\nabla\rho\|\,C/\rho_\infty$, in the mid-span
plane are shown in Fig.~\ref{fig:num_schlieren}.
The visualisations reveal the main flow features of the configuration: a laminar boundary layer developing over the sharp leading edge, separation and transition induced by the smooth backward-facing step upstream of the bump, and the subsequent development of a turbulent boundary layer that accelerates over the bump and interacts with the transonic shock, leading to shock-induced separation and the formation of a recirculation bubble.
At the shock location, the turbulent boundary layer undergoes separation, followed by reattachment further downstream on the flat plate region.
The effect of the upstream step is clearly visible, as it effectively promotes boundary-layer transition well upstream of the shock interaction region.
Both solvers exhibit similar instantaneous flow features,
with comparable shock positions and separation extent, while differences in the resolution of small-scale turbulent structures are visible, consistent with differences in effective resolution between the two discretisations.

\begin{figure}[h!]
    \centering
    \includegraphics[width=0.6\linewidth]{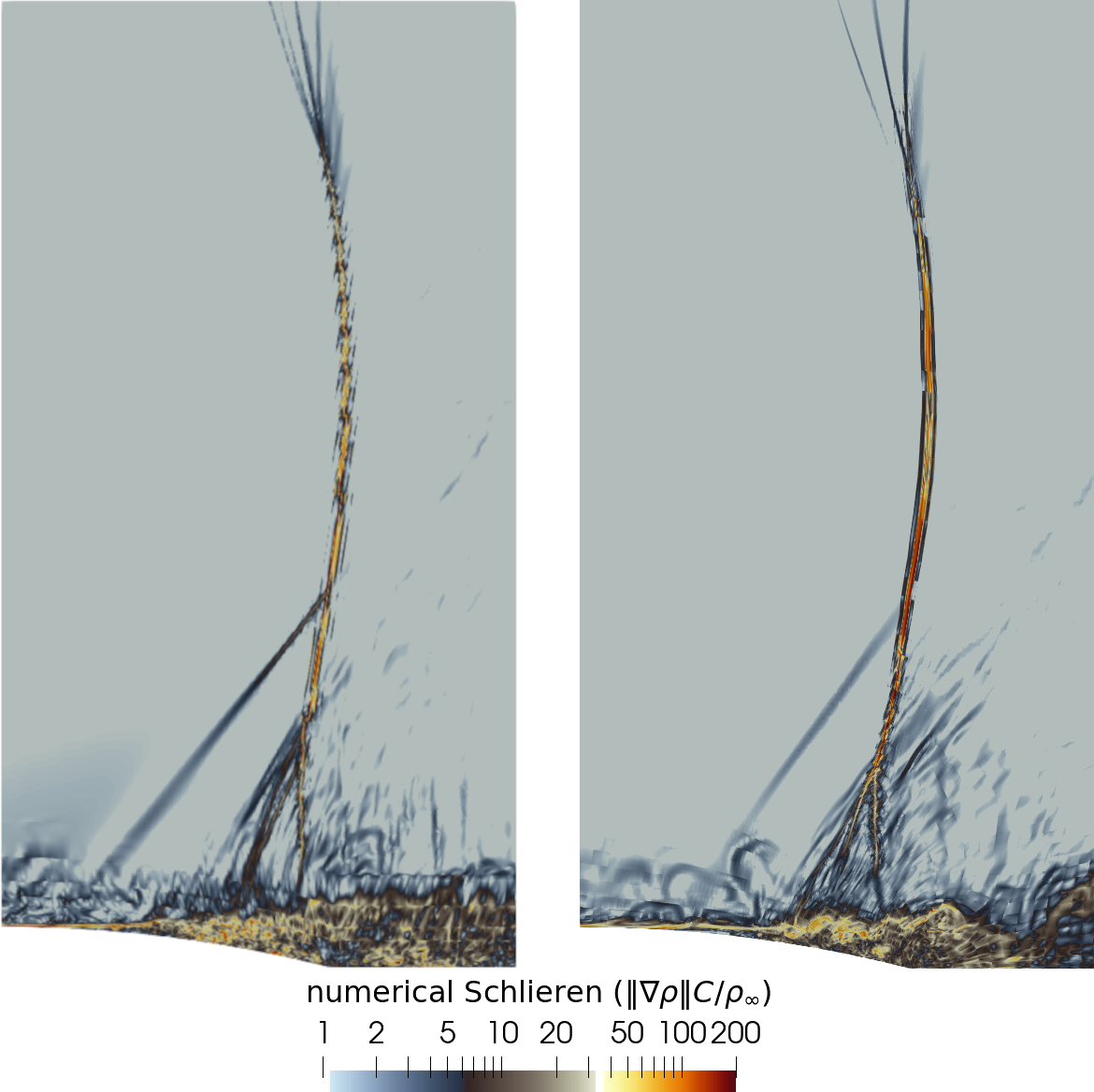}
    \caption{Instantaneous numerical
    Schlieren for HORSES3D at $P = 4$ (left) and
    MIGALE at $P = 3$ (right) in the shock region.}
    \label{fig:num_schlieren_zoom}
\end{figure}

A close-up view of the shock region is provided in
Fig.~\ref{fig:num_schlieren_zoom} for HORSES3D (left) and MIGALE (right).
Both solvers predict the shock at
comparable streamwise locations, with consistent curvature and inclination of the shock front.
The high-gradient region associated with the shock foot and the interaction with the turbulent boundary layer is captured with comparable sharpness by both discretisations.

\subsection{Mean flow contours}

\begin{figure*}[!t]
\centerline{%
  \hspace*{-0.0105\linewidth}%
  \begin{overpic}[
    width=0.72\linewidth,
    trim=0 37 0 0
  ]{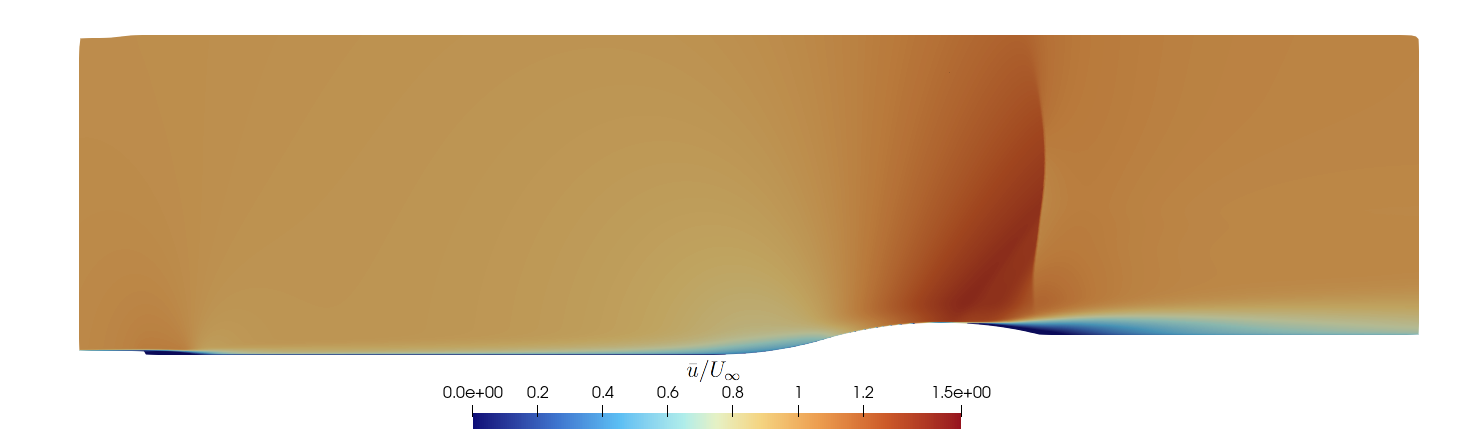}
    \put(7,19.5){%
      \tikz[baseline]{
        \node[
          fill=white,
          fill opacity=0.5,
          text opacity=1,
          inner sep=2pt
        ]{\textbf{\small HORSES3D}};
      }%
    }
  \end{overpic}%
}
\centerline{%
  \begin{overpic}[
    width=0.657\linewidth
  ]{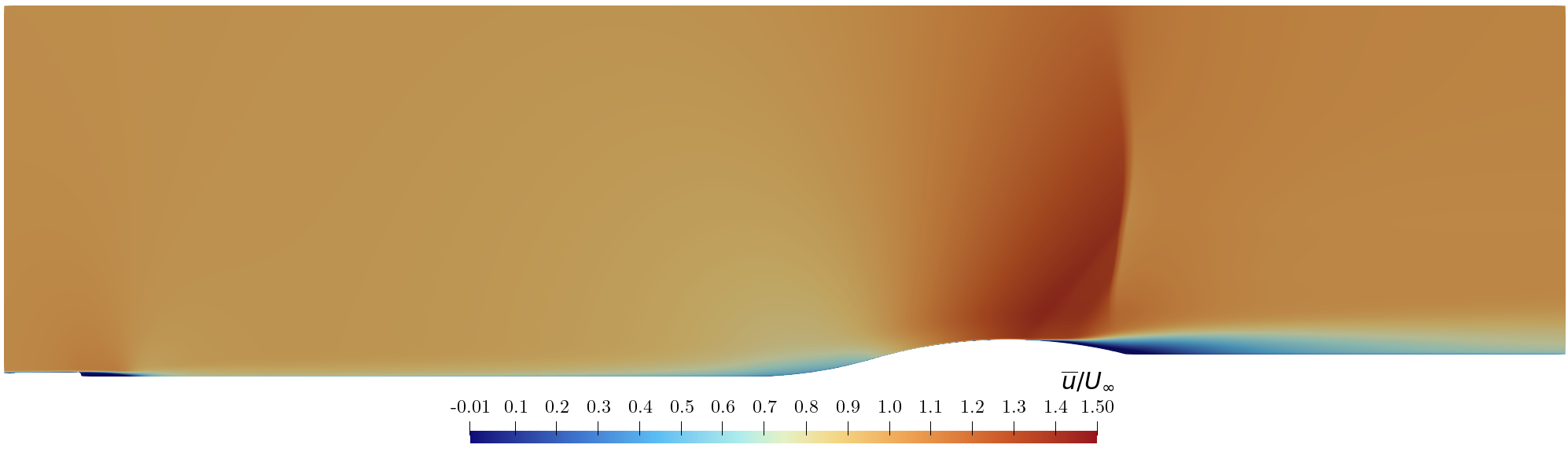}
    \put(2.3,25.5){%
      \tikz[baseline]{
        \node[
          fill=white,
          fill opacity=0.5,
          text opacity=1,
          inner sep=2pt
        ]{\textbf{\small MIGALE}};
      }%
    }
  \end{overpic}%
}

\centerline{%
  \hspace*{-0.0105\linewidth}%
  \begin{overpic}[
    width=0.72\linewidth,
    trim=0 37 0 0
  ]{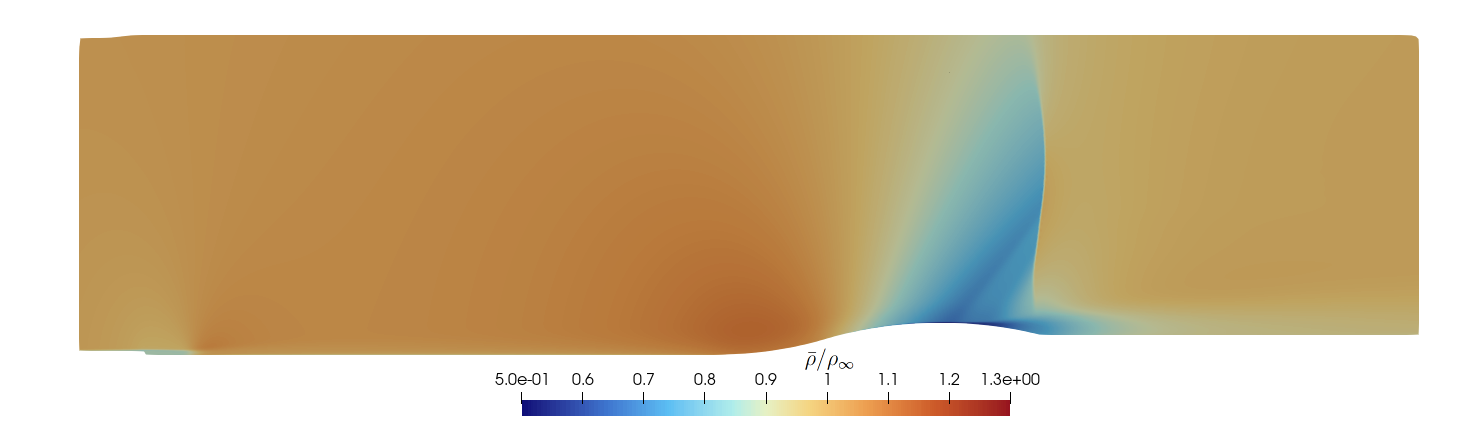}
    \put(54.,-0.7){%
      \color{white}\rule{4mm}{2mm}%
    }
    \put(7,19.5){%
      \tikz[baseline]{
        \node[
          fill=white,
          fill opacity=0.5,
          text opacity=1,
          inner sep=2pt
        ]{\textbf{\small HORSES3D}};
      }%
    }
  \end{overpic}%
}
\centerline{%
   \begin{overpic}[
   width=0.657\linewidth
   ]{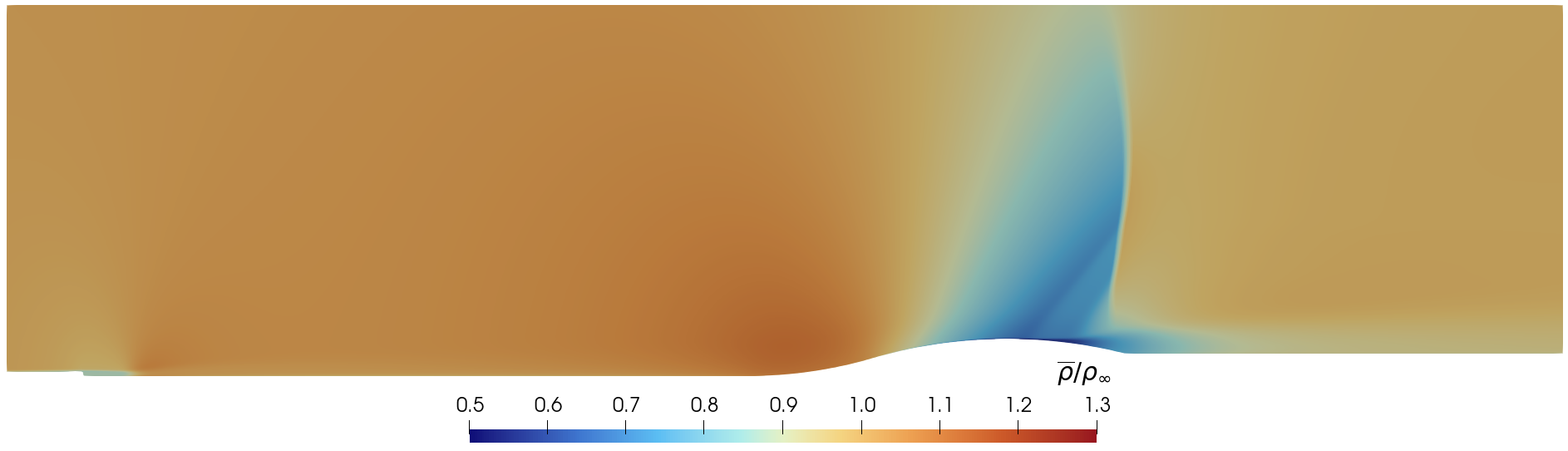}
    \put(2.3,25.5){%
      \tikz[baseline]{
        \node[
          fill=white,
          fill opacity=0.5,
          text opacity=1,
          inner sep=2pt
        ]{\textbf{\small MIGALE}};
      }%
    }
  \end{overpic}%
}

\centerline{%
  \hspace*{-0.0105\linewidth}%
  \begin{overpic}[
    width=0.72\linewidth,
    trim=0 37 0 0
  ]{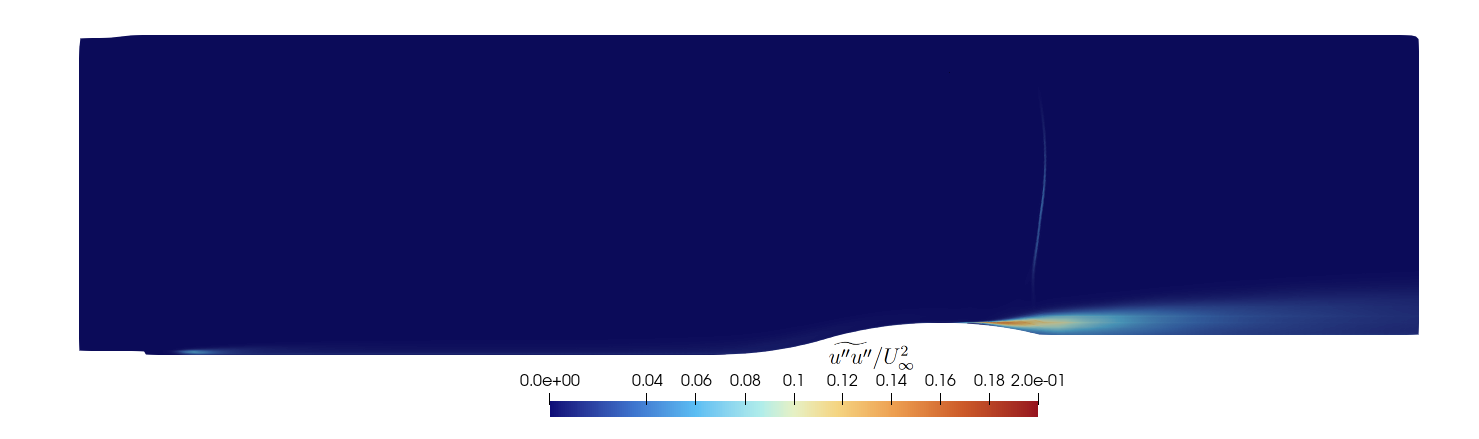}
    \put(55.8,0){%
      \color{white}\rule{9mm}{1.7mm}%
    }
    \put(7,19.5){%
      \tikz[baseline]{
        \node[
          fill=white,
          fill opacity=0.5,
          text opacity=1,
          inner sep=2pt
        ]{\textbf{\small HORSES3D}};
      }%
    }
  \end{overpic}%
}
\centerline{%
   \begin{overpic}[
   width=0.657\linewidth
   ]{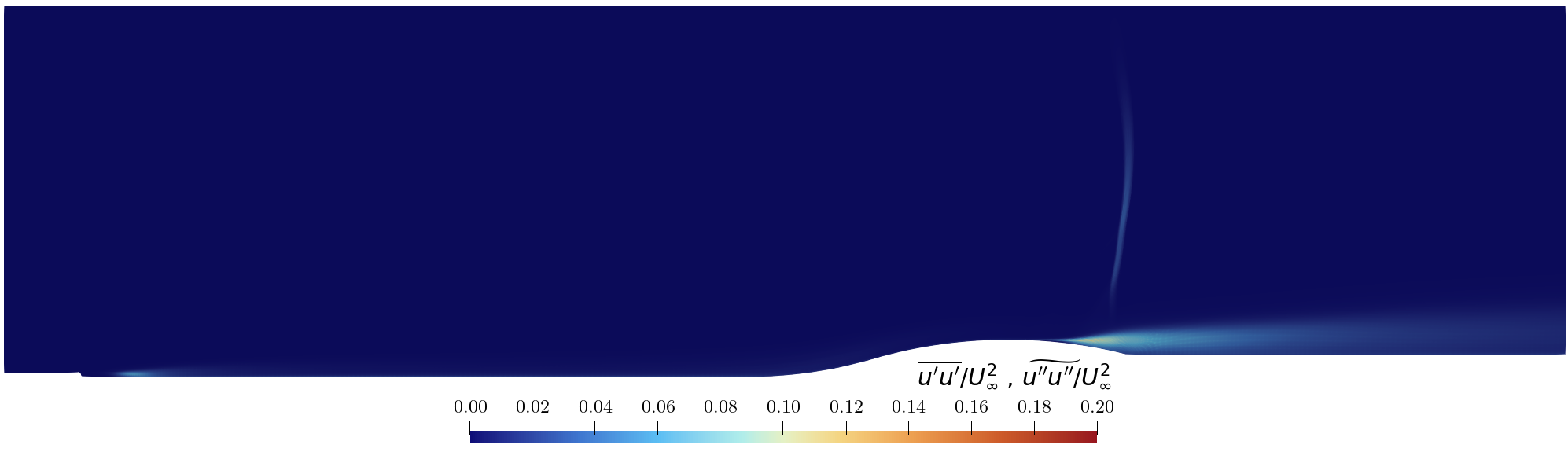}
    \put(2.3,25.5){%
      \tikz[baseline]{
        \node[
          fill=white,
          fill opacity=0.5,
          text opacity=1,
          inner sep=2pt
        ]{\textbf{\small MIGALE}};
      }%
    }
  \end{overpic}%
}

\caption{
Time- and span-averaged contour plots in the $x$-$y$ plane obtained with HORSES3D at $P = 4$ after 12~CTU of averaging and MIGALE at $P = 3$ after 12.8~CTU of averaging: Reynolds-averaged streamwise velocity $\bar{u}/U_\infty$ (top), Reynolds-averaged density $\bar{\rho}/\rho_\infty$ (middle), and streamwise Reynolds stress components (bottom), defined as $\overline{u'u'}/U_\infty^2$ for HORSES3D and $\widetilde{u''u''}/U_\infty^2$ for MIGALE.
}
\label{fig:xyplane_Averages}
\end{figure*}

Time- and span-averaged contour plots of the Reynolds-averaged streamwise velocity $\overline{u}/U_\infty$, Reynolds-averaged density $\overline{\rho}/\rho_\infty$, and streamwise Reynolds stress components are shown in Figure~\ref{fig:xyplane_Averages} for HORSES3D at $P=4$ and MIGALE at $P=3$ after 12~CTU and 12.8~CTU of averaging, respectively.
The Reynolds stress components are defined as $\overline{u'u'}/U_\infty^2$ for HORSES3D and $\widetilde{u''u''}/U_\infty^2$ for MIGALE, consistently with the different statistics available from the two solvers.

The mean velocity field reveals the main flow features of the configuration: a developed upstream boundary layer, transonic acceleration over the bump crest, a sharp velocity drop at the shock foot near $x/C \approx 0.60$, and a well-defined separation bubble with clear reattachment downstream.
The mean density contours show the characteristic density increase across the shock and the low-density region associated with the recirculation bubble, consistent with the expected transonic flow behaviour.
The Reynolds stress contours show that the intensity of streamwise velocity fluctuations is primarily concentrated in the near-wall region upstream of the shock and in the separated shear layer bounding the recirculation bubble, with the highest levels observed in the shock foot and reattachment region.

As already discussed in Section~\ref{sec:statistical_convergerce}, the two solvers provide different Reynolds stress statistics, which are therefore not directly comparable.
Nevertheless, both sets of contours show qualitatively similar flow features.
It is interesting to note that the Reynolds-averaged correlations $\overline{u'u'}$ obtained with HORSES3D are generally higher than the Favre-averaged correlations $\widetilde{u''u''}$ obtained with MIGALE.
This observation suggests that compressibility effects may play a significant role, although their contribution cannot be  isolated from differences between the numerical solutions.
The smoothness and spatial coherence of all three fields suggest that the averaging windows provide statistically representative flow quantities.
The statistical convergence is further assessed quantitatively in Section~\ref{sec:statistical_convergerce}.

\subsection{Mean surface quantities}

\begin{figure}[h!]
    \centering
    \includegraphics[width=0.9\linewidth]{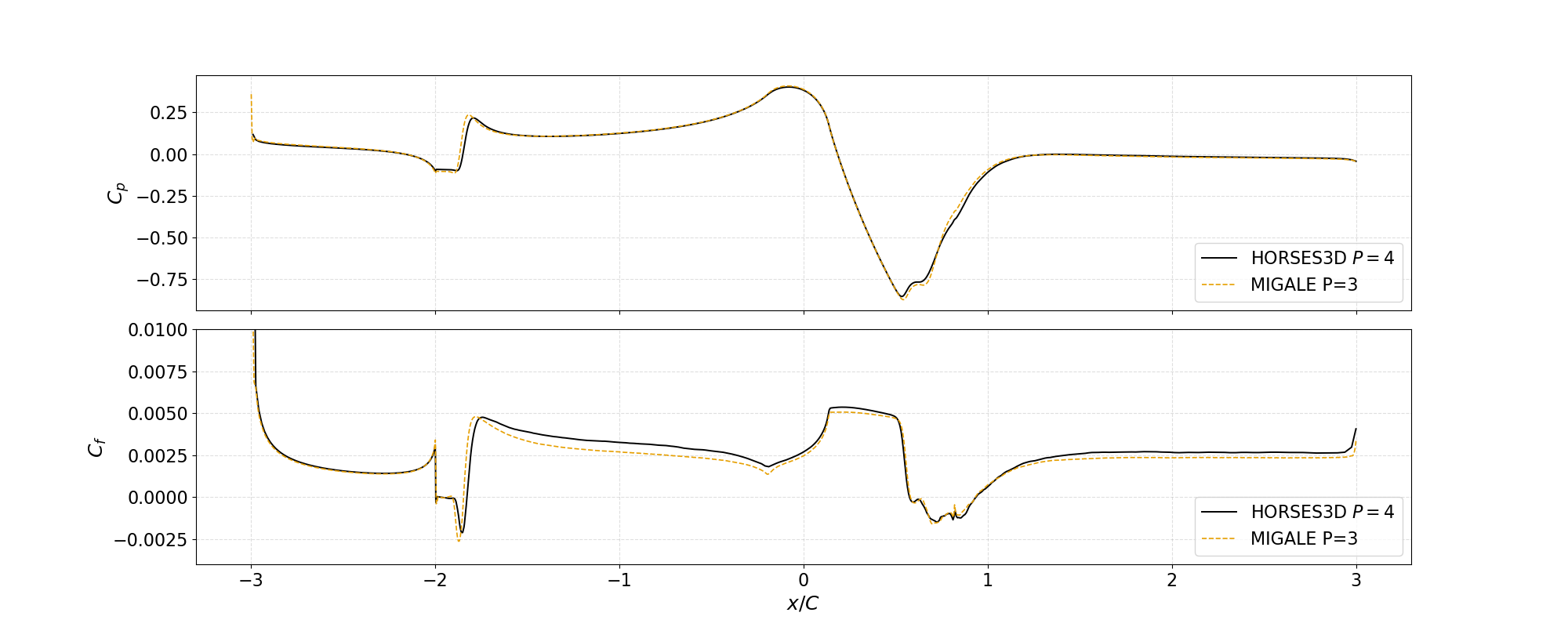}
    \caption{$C_p$ (top) and $C_f$ (bottom) distributions along the bump
    surface as a function of streamwise position $x/C$, obtained with
    HORSES3D at $P = 4$ and MIGALE at $P = 3$.}
    \label{fig:Cp_Cf}
\end{figure}

The time-averaged pressure coefficient {$C_p$ and
skin-friction coefficient $C_f$}
distributions along the bump surface are reported in Fig.~\ref{fig:Cp_Cf}.
Both solvers produce results in close agreement across the entire streamwise extent of the domain.

The $C_p$ distribution exhibits the characteristic features of a transonic
bump flow: a mild adverse pressure gradient upstream of the shock, a sharp
pressure rise at the shock foot near $x/C \approx 0.60$, and a progressive
pressure recovery downstream of reattachment. The $C_f$ distribution provides
a direct indicator of the separation topology. Two distinct regions of negative
$C_f$ are identified: a first separation associated with the upstream step at
$x/C \approx -1.9$, which is short and of limited extent, and a primary
shock-induced separation bubble located downstream of the shock foot. The
streamwise extent of the separated regions is summarised in
Table~\ref{tab:separation}.

\begin{table}[h!]
\centering
\caption{Streamwise extent of the separated flow regions identified from the
mean $C_f < 0$ criterion, for HORSES3D at $P = 4$ and MIGALE at $P = 3$.}
\label{tab:separation}

\begin{tabular}{ccccc}
\hline

& \multicolumn{2}{c}{Step}
& \multicolumn{2}{c}{Shock-induced} \\

& \multicolumn{2}{c}{separation}
& \multicolumn{2}{c}{separation} \\

\cline{2-3} \cline{4-5}

\multirow{2}{*}{Solver}
& Region
& Length
& Region
& Length \\

& $x/C$
& $\Delta x/C$
& $x/C$
& $\Delta x/C$ \\

\hline

HORSES3D
& $[-1.997,\,-1.830]$
& $0.167$
& $[0.576,\,0.936]$
& $0.360$ \\

MIGALE
& $[-1.995,\,-1.850]$
& $0.145$
& $[0.585,\,0.930]$
& $0.345$ \\

\hline
\end{tabular}

\end{table}

The agreement between the two solvers in both $C_p$ and $C_f$ is
good upstream of the shock and in the recovery region.
Minor differences are visible in the step-induced separation region, where HORSES3D predicts a slightly later reattachment than MIGALE, resulting in a marginally longer separation region.
Good agreement is also observed for the main shock-induced separation bubble, with closely matching separation and reattachment locations and a difference of approximately 4\% in the predicted separation length.

\subsection{Mean velocity profiles}

\begin{figure}[htbp]
    \centering
    \includegraphics[width=0.24\textwidth]{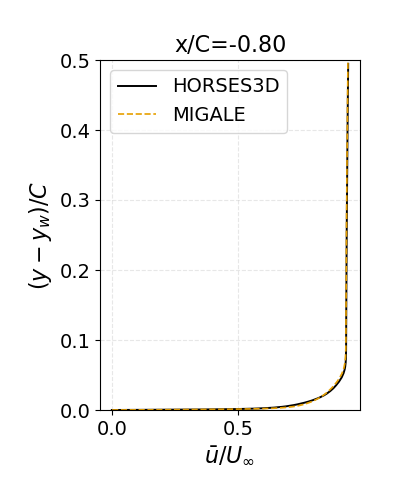}
    \hfill
    \includegraphics[width=0.24\textwidth]{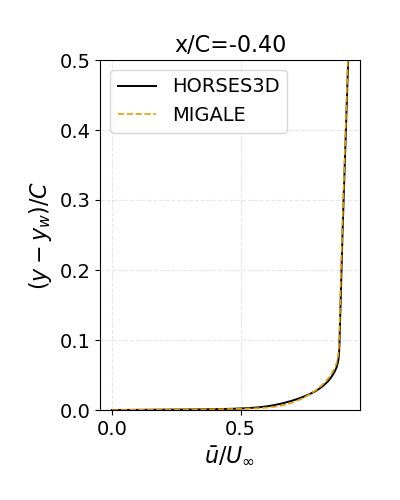}
    \hfill
    \includegraphics[width=0.24\textwidth]{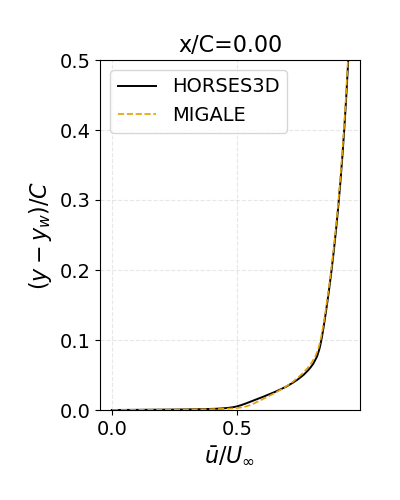}
    \hfill
    \includegraphics[width=0.24\textwidth]{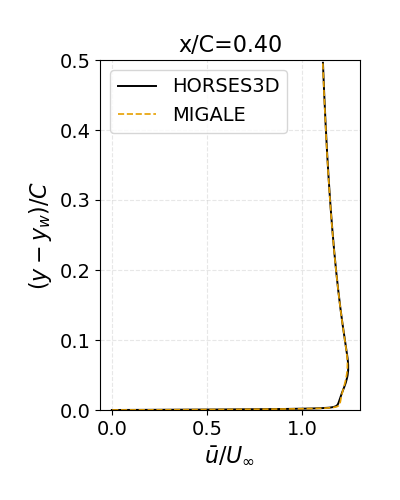}

    \includegraphics[width=0.24\textwidth]{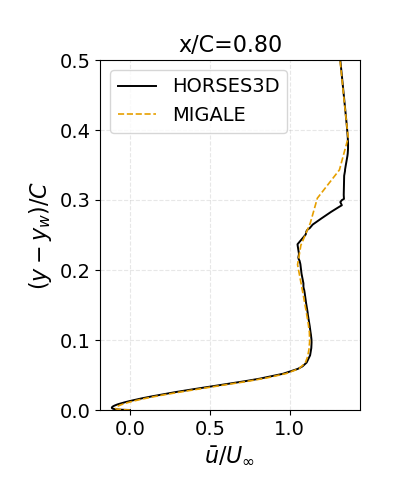}
    \hfill
    \includegraphics[width=0.24\textwidth]{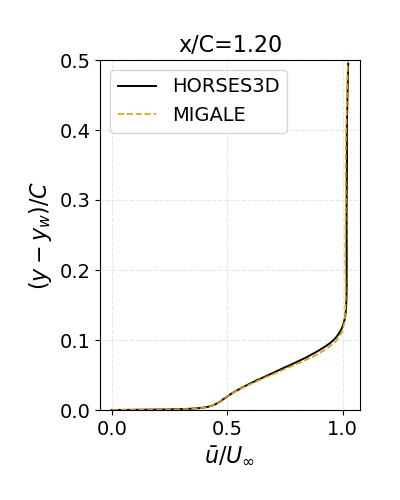}
    \hfill
    \includegraphics[width=0.24\textwidth]{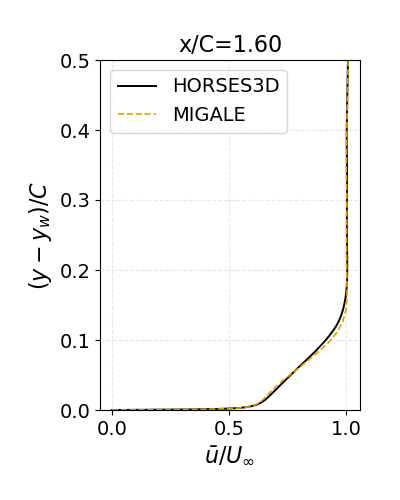}
    \hfill
    \includegraphics[width=0.24\textwidth]{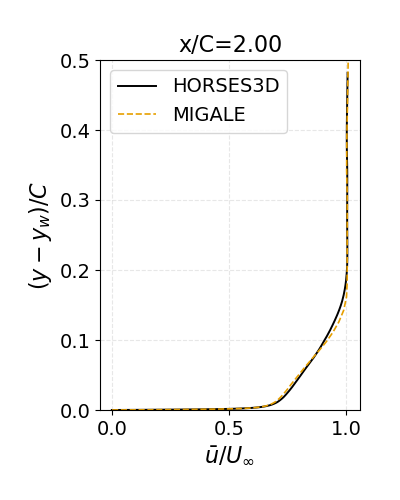}
    \caption{Comparison of mean streamwise velocity profiles $\bar{u}$ obtained
    with HORSES3D at $P = 4$ and MIGALE at $P = 3$, at streamwise stations
    $x/C = -0.8$, $-0.4$, $0.0$, $0.4$, $0.8$, $1.2$, $1.6$, and $2.0$.}
    \label{fig:u_profiles_comparison}
\end{figure}

Mean streamwise velocity profiles $\bar{u}$, non-dimensionalised by the
freestream velocity $U_\infty$ and plotted as a function of
$(y - y_w)/C$ where $y_w$ denotes the local wall-normal coordinate of
the bump surface, are shown at eight streamwise stations ranging from
$x/C = -0.8$ to $x/C = 2.0$ in Fig.~\ref{fig:u_profiles_comparison}.

Upstream of the shock
($x/C = -0.8$ to $x/C = 0.4$), both solvers produce virtually identical
profiles, with a well-developed turbulent boundary layer characterised by
the expected logarithmic region and a smooth approach to the freestream
velocity. At $x/C = 0.4$, a slight acceleration of the boundary layer edge
is visible, consistent with the transonic acceleration over the bump crest.

At $x/C = 0.8$, the profiles exhibit a significant velocity deficit and a
region of reversed flow near the wall, confirming the presence of the
shock-induced separation bubble. The two solvers agree well in the location
and extent of the recirculation region, although minor differences in the
magnitude of the velocity deficit are observed. Downstream of reattachment
($x/C = 1.2$ to $x/C = 2.0$), the profiles progressively recover towards a
canonical turbulent boundary layer shape, with both solvers showing
consistent recovery rates.

\begin{figure}[htbp]
    \centering
    \includegraphics[width=0.24\textwidth]{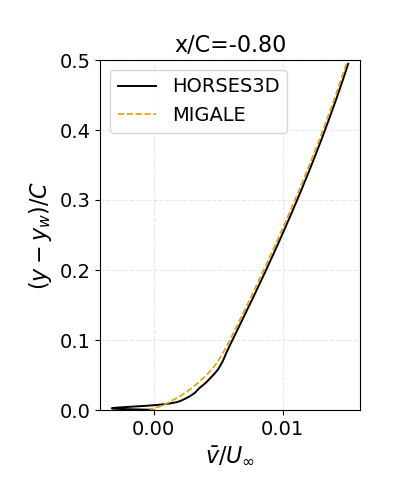}
    \hfill
    \includegraphics[width=0.24\textwidth]{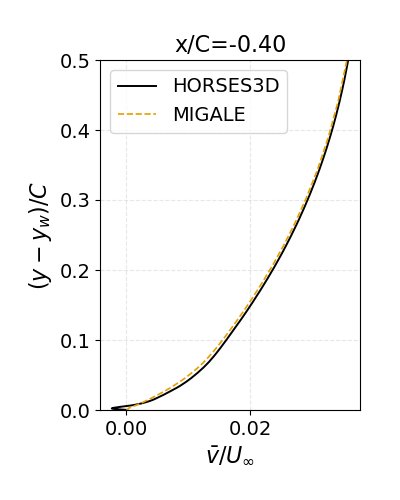}
    \hfill
    \includegraphics[width=0.24\textwidth]{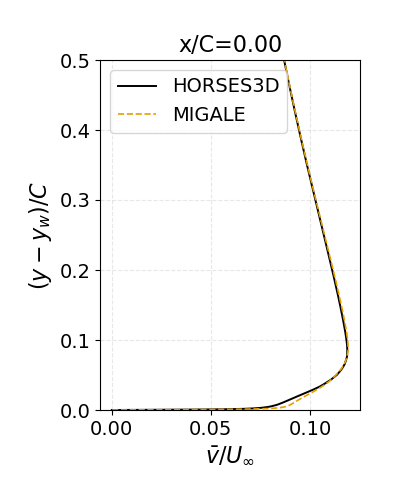}
    \hfill
    \includegraphics[width=0.24\textwidth]{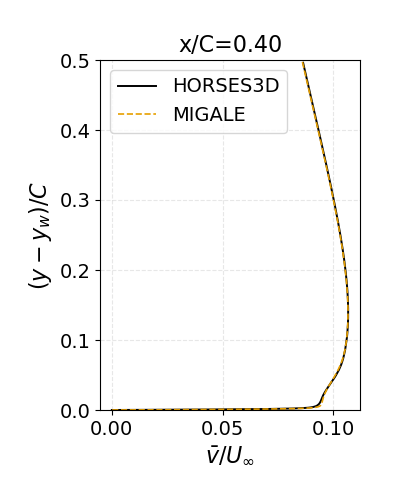}

    \includegraphics[width=0.24\textwidth]{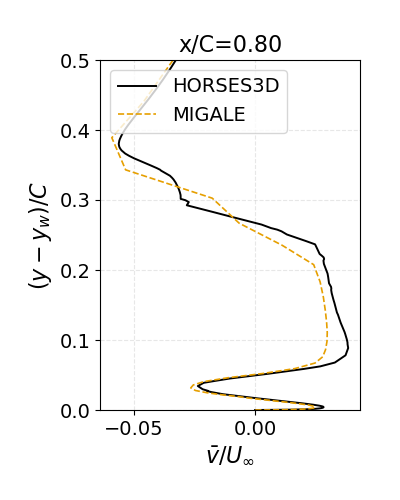}
    \hfill
    \includegraphics[width=0.24\textwidth]{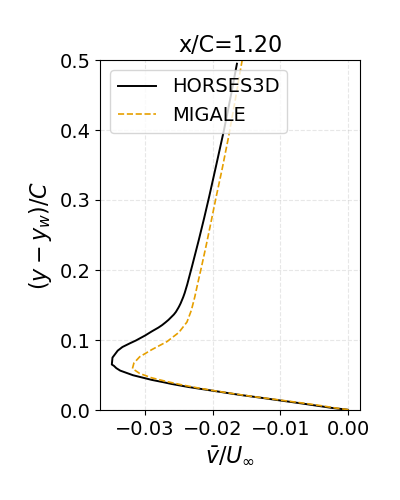}
    \hfill
    \includegraphics[width=0.24\textwidth]{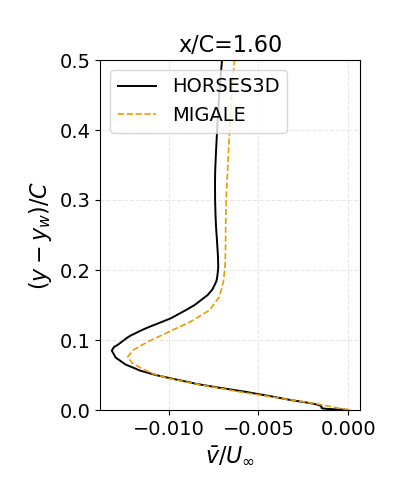}
    \hfill
    \includegraphics[width=0.24\textwidth]{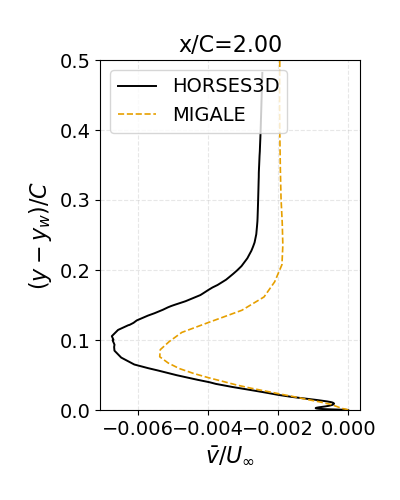}
    \caption{Comparison of mean wall-normal velocity profiles $\bar{v}$ obtained
    with HORSES3D at $P = 4$ and MIGALE at $P = 3$, at streamwise stations
    $x/C = -0.8$, $-0.4$, $0.0$, $0.4$, $0.8$, $1.2$, $1.6$, and $2.0$.}
    \label{fig:v_profiles_comparison}
\end{figure}

The wall-normal velocity profiles $\bar{v}$, shown in
Fig.~\ref{fig:v_profiles_comparison}, provide complementary information on
the flow deflection induced by the separation bubble. Upstream of the shock,
$\bar{v}$ is small and positive, reflecting the slight displacement effect of
the growing boundary layer. At and downstream of the shock ($x/C = 0.8$ to
$x/C = 2.0$), the wall-normal velocity profiles exhibit a pronounced negative
lobe at the outer edge of the boundary layer, associated with the flow
deflection induced by the pressure recovery and reattachment. The most
significant discrepancy between the two solvers is observed in this region:
HORSES3D predicts a larger negative $\bar{v}$ lobe at $x/C = 0.8$--$1.6$,
suggesting a slightly stronger downwash associated with the reattachment
process. This difference reflects the sensitivity of the wall-normal velocity
to the precise location and dynamics of the reattachment point.

\subsection{Reynolds-averaged stress profiles}

\begin{figure}[htbp]
    \centering
    \includegraphics[width=0.24\textwidth]{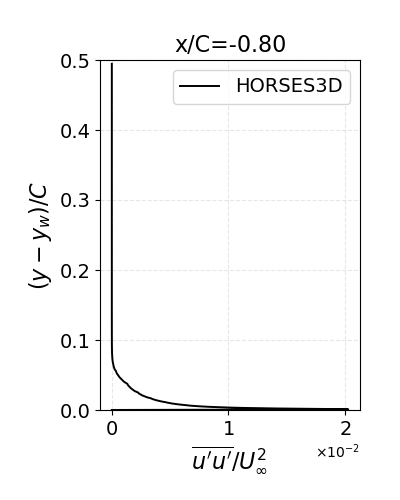}
    \hfill
    \includegraphics[width=0.24\textwidth]{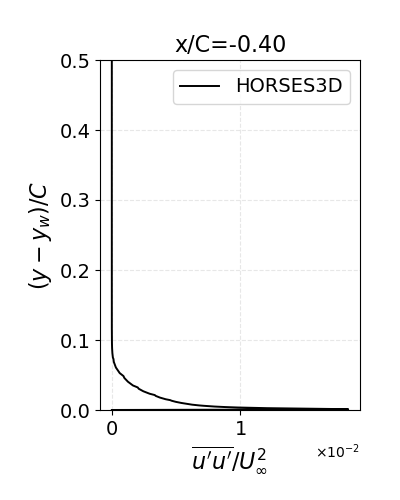}
    \hfill
    \includegraphics[width=0.24\textwidth]{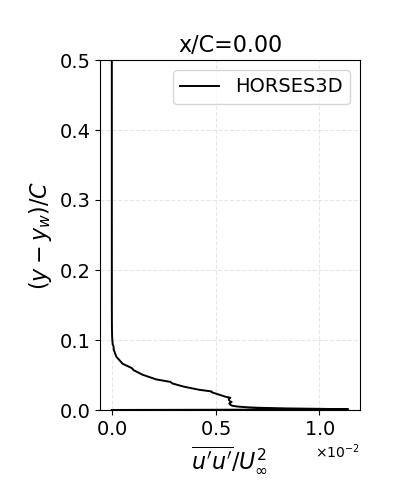}
    \hfill
    \includegraphics[width=0.24\textwidth]{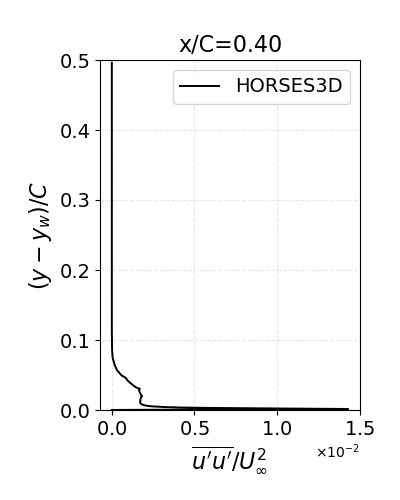}

    \includegraphics[width=0.24\textwidth]{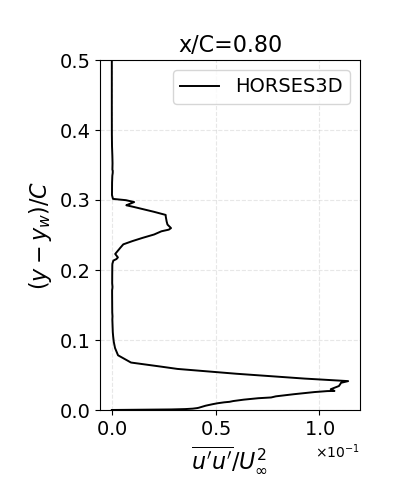}
    \hfill
    \includegraphics[width=0.24\textwidth]{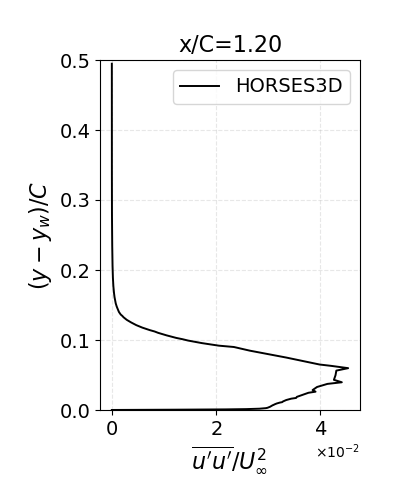}
    \hfill
    \includegraphics[width=0.24\textwidth]{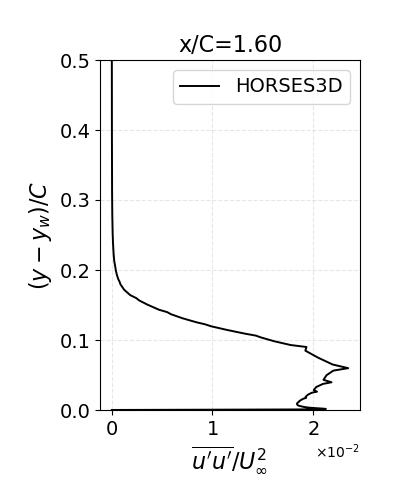}
    \hfill
    \includegraphics[width=0.24\textwidth]{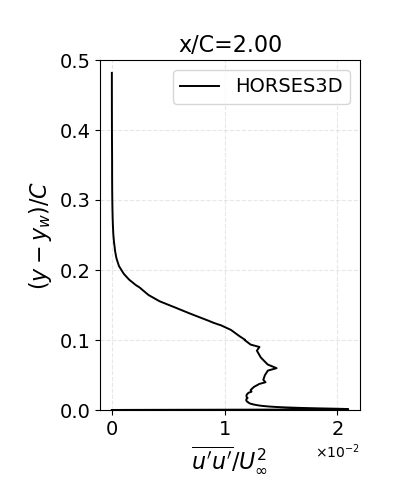}

    
    \includegraphics[width=0.24\textwidth]{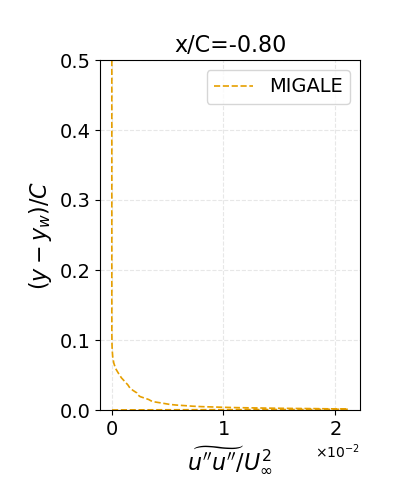}
    \hfill
    \includegraphics[width=0.24\textwidth]{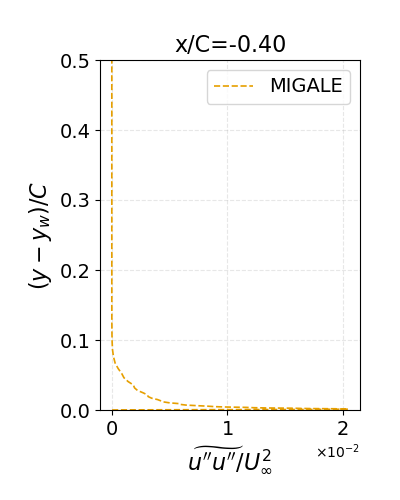}
    \hfill
    \includegraphics[width=0.24\textwidth]{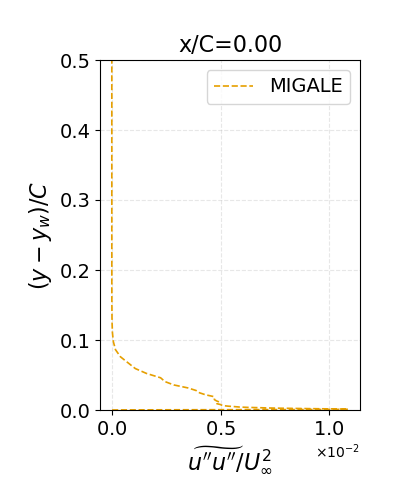}
    \hfill
    \includegraphics[width=0.24\textwidth]{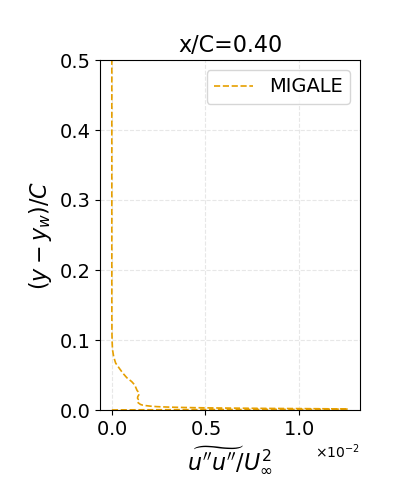}

    \includegraphics[width=0.24\textwidth]{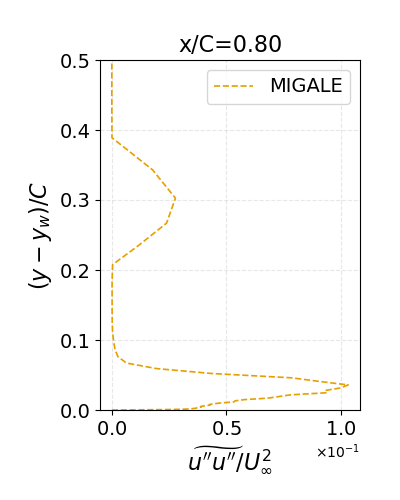}
    \hfill
    \includegraphics[width=0.24\textwidth]{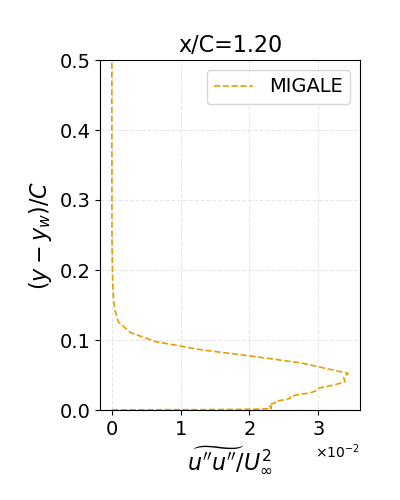}
    \hfill
    \includegraphics[width=0.24\textwidth]{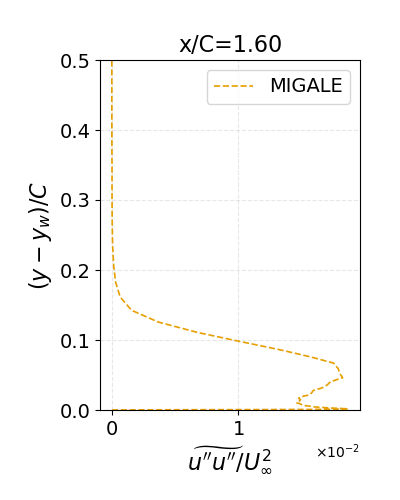}
    \hfill
    \includegraphics[width=0.24\textwidth]{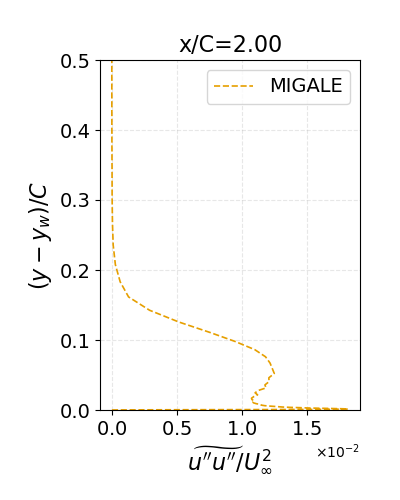}
    \caption{
    Streamwise normal stress profiles at $x/C = -0.8$, $-0.4$, $0.0$, $0.4$, $0.8$, $1.2$, $1.6$, and $2.0$. Top two rows: HORSES3D at $P = 4$, using Reynolds-averaged correlations $\overline{u'u'}/U_\infty^2$. Bottom two rows: MIGALE at $P = 3$, using Favre-averaged correlations $\widetilde{u''u''}/U_\infty^2$. The two statistical quantities are presented separately and are not intended for direct quantitative comparison.}
    \label{fig:Rexx_profiles_comparison}
\end{figure}

\begin{figure}[htbp]
    \centering
    \includegraphics[width=0.24\textwidth]{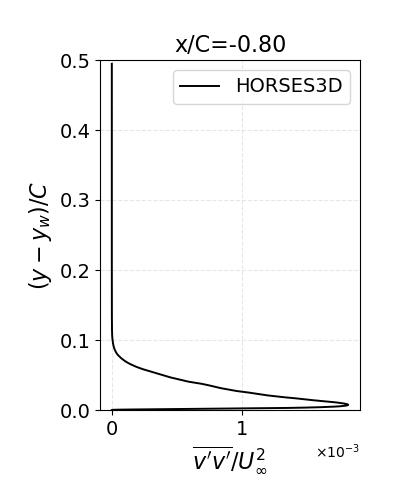}
    \hfill
    \includegraphics[width=0.24\textwidth]{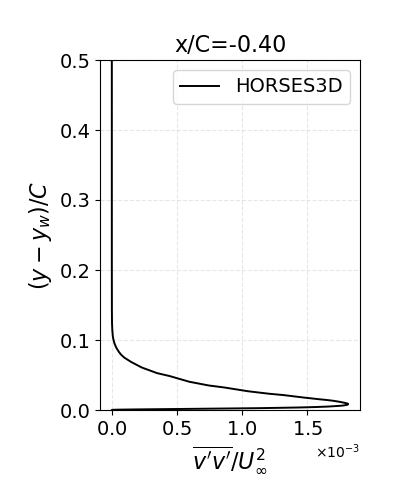}
    \hfill
    \includegraphics[width=0.24\textwidth]{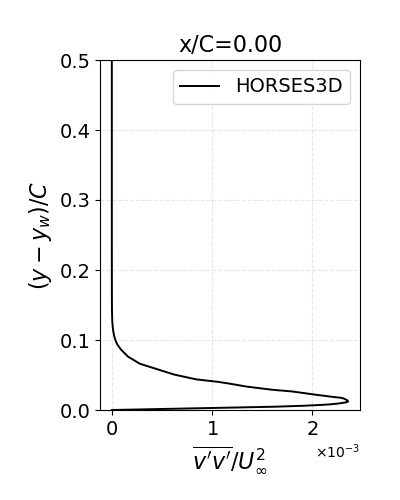}
    \hfill
    \includegraphics[width=0.24\textwidth]{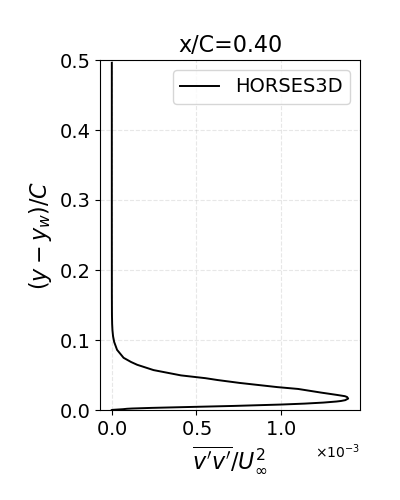}

    \includegraphics[width=0.24\textwidth]{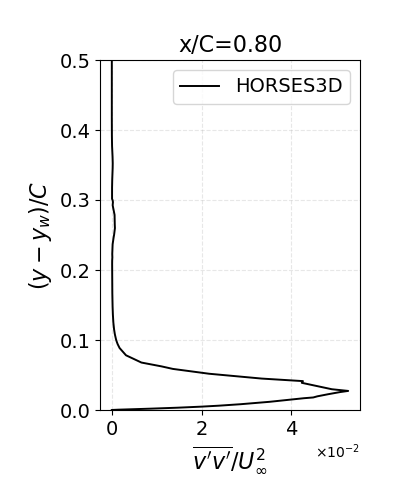}
    \hfill
    \includegraphics[width=0.24\textwidth]{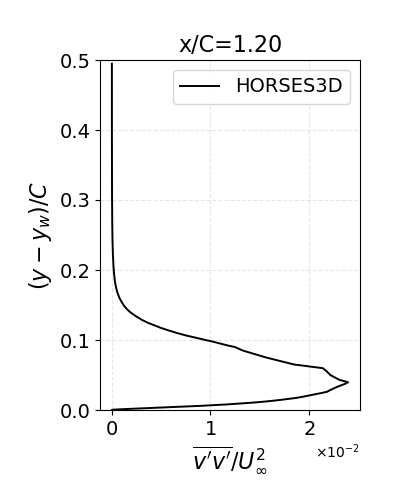}
    \hfill
    \includegraphics[width=0.24\textwidth]{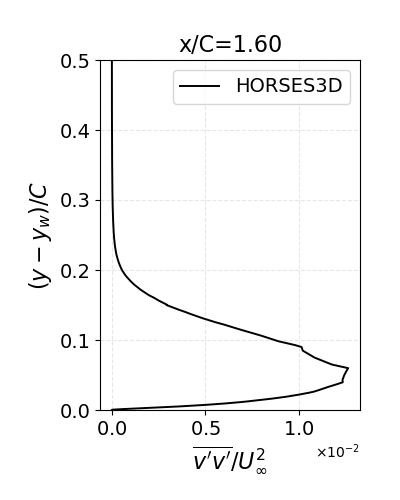}
    \hfill
    \includegraphics[width=0.24\textwidth]{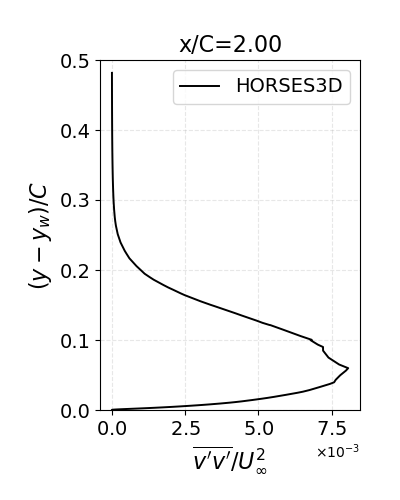}

    
    \includegraphics[width=0.24\textwidth]{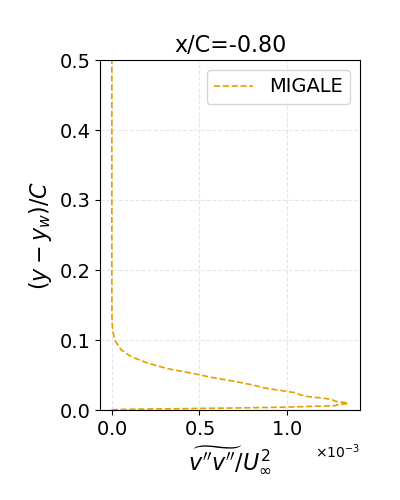}
    \hfill
    \includegraphics[width=0.24\textwidth]{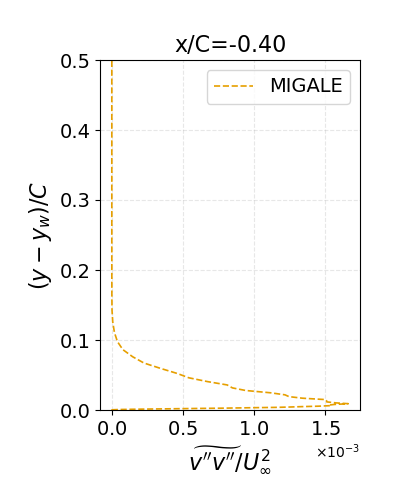}
    \hfill
    \includegraphics[width=0.24\textwidth]{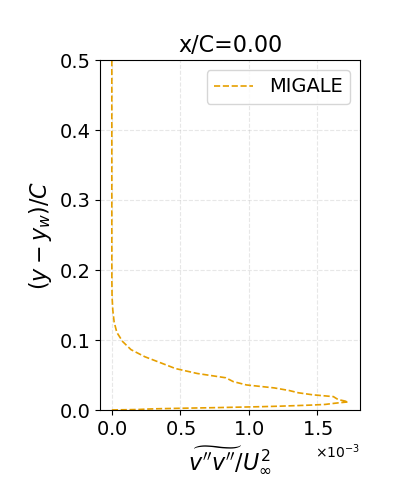}
    \hfill
    \includegraphics[width=0.24\textwidth]{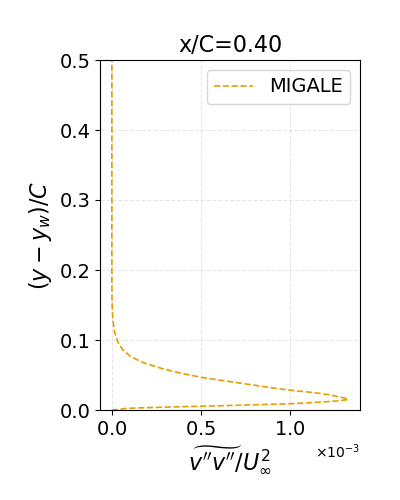}

    \includegraphics[width=0.24\textwidth]{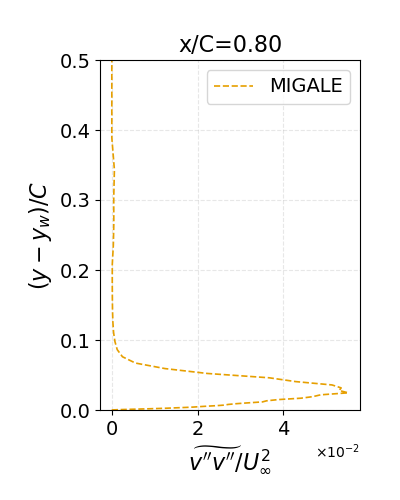}
    \hfill
    \includegraphics[width=0.24\textwidth]{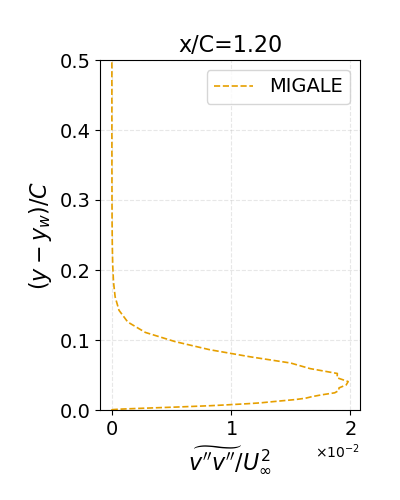}
    \hfill
    \includegraphics[width=0.24\textwidth]{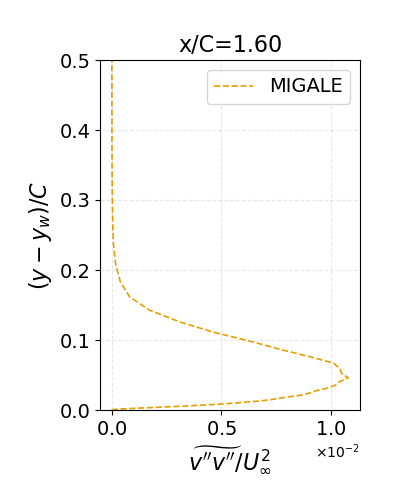}
    \hfill
    \includegraphics[width=0.24\textwidth]{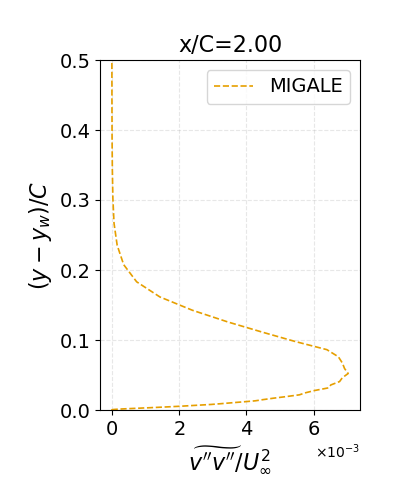}
    \caption{
    Wall-normal normal stress profiles at $x/C = -0.8$, $-0.4$, $0.0$, $0.4$, $0.8$, $1.2$, $1.6$, and $2.0$. Top two rows: HORSES3D at $P = 4$, using Reynolds-averaged correlations $\overline{v'v'}/U_\infty^2$. Bottom two rows: MIGALE at $P = 3$, using Favre-averaged correlations $\widetilde{v''v''}/U_\infty^2$. The two statistical quantities are presented separately and are not intended for direct quantitative comparison.}
    \label{fig:Reyy_profiles_comparison}
\end{figure}

The dimensionless streamwise and wall-normal Reynolds stress components are shown in Fig.~\ref{fig:Rexx_profiles_comparison} and Fig.~\ref{fig:Reyy_profiles_comparison}, respectively.
As discussed in Section~\ref{sec:statistical_convergerce}, the available statistics differ between the two solvers.
HORSES3D provides the Reynolds-averaged correlations of Reynolds velocity fluctuations, $\overline{u'u'}/U_\infty^2$ and $\overline{v'v'}/U_\infty^2$, whereas MIGALE provides the Favre-averaged correlations of Favre velocity fluctuations, $\widetilde{u''u''}/U_\infty^2$ and $\widetilde{v''v''}/U_\infty^2$.
The results are therefore presented separately for each solver, without a direct quantitative comparison.

Upstream of the shock ($x/C = -0.8$ to $x/C = 0.4$), the profiles show a near-wall peak consistent with the buffer layer maximum of a canonical turbulent boundary layer for both solvers.
At $x/C = 0.8$, the main peak has shifted away from the wall, following the separated shear layer, where turbulent fluctuations are most intense.
A second, smaller peak appears farther from the wall, mainly associated with velocity fluctuations induced by the presence of the shock at this streamwise location.
Downstream of the shock ($x/C = 1.2$ to $x/C = 2.0$), the main peak diminishes progressively and the profiles recover a shape consistent with a recovering turbulent boundary layer in both sets of results.

The wall-normal Reynolds stress component is generally smaller than the streamwise component in attached turbulent boundary layers, particularly near the wall, where wall-blocking effects suppress wall-normal velocity fluctuations.
The profiles upstream of the shock show this behaviour for both solvers.
In the separated and reattaching region ($x/C = 0.8$--$1.6$), the wall-normal Reynolds stress component is amplified, consistently with the enhanced velocity fluctuations associated with the large-scale dynamics of the separation bubble.
Further downstream, beyond reattachment, both solvers show a progressive reduction of the wall-normal Reynolds stress component.

Overall, the Reynolds stress profiles obtained with HORSES3D and MIGALE exhibit qualitatively similar features, including near-wall peaks in the attached boundary layer, enhanced velocity fluctuations in the shock interaction region, and a progressive recovery downstream.
However, differences in the stress levels are observed, particularly in the outer region of the separated and reattaching boundary layer.
Since the two solvers provide different statistical quantities, a direct quantitative comparison between their Reynolds stress profiles is not appropriate.
These observations highlight the importance of using consistent statistical definitions when comparing compressible flow simulations.
In addition, compressibility effects may contribute significantly to the differences between Reynolds- and Favre-based statistics, although their contribution cannot be quantified from the present results.
This possibility should be carefully considered in future studies, particularly when DNS data become available for the proposed test case, to ensure meaningful comparisons between different numerical approaches.

\section{Conclusion}
\label{sec:conclusions}

A new fully defined computational test case for the
investigation of shock-induced turbulent boundary-layer separation has
been introduced and characterised through scale-resolving Discontinuous
Galerkin simulations.
The configuration is designed to reduce some of the ambiguities associated with the numerical reproduction of existing experimental configurations by promoting transition to turbulence through a physical mechanism, avoiding artificial tripping strategies and the confinement effects typical of wall-bounded experimental arrangements, and adopting a planar formulation that allows an extended
spanwise domain.
The proposed test case is intended as a reproducible canonical configuration suitable for scale-resolving simulations, code-to-code comparisons, and future turbulence model assessment activities.

Two independent high-order solvers, HORSES3D and MIGALE, both operating within the Implicit Large Eddy Simulation framework, have been employed to produce the first numerical characterisation of the proposed test case.
A comparison across polynomial degrees, spanning $P = 2$--$4$ for HORSES3D and $P = 1$--$3$ for MIGALE, has been adopted to assess the sensitivity of the results to spatial discretisation.
The analysis of the time-averaged $C_p$ and $C_f$ distributions shows a reduced sensitivity of the mean flow topology to polynomial degree at the higher degrees considered, with progressively closer predictions between the two solvers.
The subsequent numerical characterisation is therefore
based on HORSES3D at $P = 4$ and MIGALE at $P = 3$, corresponding
to the highest polynomial degrees considered for each solver.

The mean flow quantities obtained with the two solvers show good agreement, with close predictions of the streamwise and wall-normal mean velocity profiles upstream of the shock and in the downstream recovery region.
The Reynolds stress profiles exhibit qualitatively similar features, including near-wall peaks in the attached boundary layer, enhanced fluctuations in the shock--boundary-layer interaction region, and a progressive recovery downstream.
However, since HORSES3D and MIGALE provide Reynolds stress statistics based on different averaging definitions, a direct quantitative comparison of the stress levels is not appropriate with the current simulation results.

The configuration successfully reproduces the main physical features of transonic shock-induced separation: laminar-to-turbulent transition upstream of the bump, a well-developed turbulent boundary layer approaching the shock, shock-induced separation with a clearly defined recirculation bubble, and progressive recovery of the boundary layer downstream of reattachment.
The two separated regions identified from the mean $C_f$ distribution, namely a short step-induced separation near $x/C \approx -1.9$ and the primary shock-induced bubble extending over approximately $0.35C$, are consistently captured by both solvers.

Further insight into the flow physics, including the unsteady dynamics of the separated region and the turbulent energy budget within the interaction region, could be obtained from future simulations at higher spatial resolution.
The configuration is made available as an open computational test case for the community, with the aim of fostering systematic comparisons between scale-resolving methods and supporting the development of next-generation turbulence models.

\appendix
\section{Design of the new shock/boundary-layer interaction test case}
\label{app:origin}

Shock-wave/turbulent-boundary-layer interactions over transonic bump configurations have been extensively investigated in the literature, with the Bachalo--Johnson bump representing one of the most widely adopted reference cases~\cite{BachaloJohnson1986}.
The present configuration is inspired by the physical mechanisms underlying these classical arrangements, but has been specifically redesigned for scale-resolving numerical investigations.

Rather than resulting from a direct adaptation of an experimental setup, the proposed configuration emerged from a sequence of physically and numerically motivated design decisions aimed at defining a simplified and easily reproducible canonical test case for shock-induced turbulent-boundary-layer separation.
In particular, the objective was to retain the essential flow physics of the original case while minimising ambiguities associated with confinement effects, artificial transition forcing, boundary-condition definition, and geometric constraints typical of experimental-derived configurations.
The main design choices are described below.
Its development was supported by a series of preliminary RANS \(k\)-\(\omega\) computations aimed at assessing the sensitivity of the interaction to both geometrical modifications and operating conditions.

As a first step, a planar geometry was selected instead of the axisymmetric layouts.
This choice allows the use of sufficiently extended spanwise computational domains while reducing the risk of artificial correlations in the turbulent flow associated with limited circumferential extent.
The planar configuration also provides a homogeneous Cartesian spanwise direction, facilitating the extraction and interpretation of turbulence statistics.

As a second design step, attention was devoted to the definition of the bump geometry.
Since the proposed configuration was intended to preserve the essential interaction physics of the Bachalo--Johnson test case, the bump profile was maintained as close as possible to the original geometry.
Only minor modifications were introduced in order to obtain simplified and fully rational ratios between the characteristic geometrical dimensions of the configuration, thereby facilitating its parametrization and reproducibility.

As a third design step, attention was devoted to obtaining a turbulent boundary layer upstream of the bump with easily reproducible characteristics. For this reason, the transition process was intentionally promoted without relying on artificial tripping procedures or complex inflow forcing strategies. Instead, transition was triggered through physical geometrical features of the configuration itself.
Several preliminary geometrical arrangements were investigated during the development process.
Initial rounded and elliptical leading-edge geometries promoted transition effectively through the generation of strong local accelerations and adverse pressure gradients.
However, these arrangements also generated localized supersonic regions accompanied by shock formation, thereby introducing additional flow features that reduced the simplicity and reproducibility of the transition process.
Sharper triangular leading-edge geometries were subsequently considered in order to suppress the formation of these additional shocks. While these configurations successfully maintained a fully subsonic upstream flow evolution, they did not promote transition.
The final configuration was therefore obtained by combining a sharp leading-edge geometry with a small rounded backward-facing step.
In particular, the step height was selected to ensure a sufficiently robust adverse-pressure-gradient-driven transition process, thereby avoiding intermittent behaviour, which could lead to the emergence of low-frequency dynamics associated with the transition region.
Such dynamics would strongly affect the quality of the collected turbulence statistics and substantially increase the averaging time required for statistical convergence.
In addition, the rounded step simplifies mesh generation.

A final geometrical refinement concerned the downstream flat-plate section located after the bump region.
Due to the stronger flow acceleration generated by the planar configuration, preliminary computations showed that the original downstream plate elevation led to a recirculation region downstream of the shock significantly larger than that typically observed in the axisymmetric Bachalo--Johnson configuration.
In order to obtain a recirculation length comparable to that of the Bachalo--Johnson configuration, a vertical offset of the downstream flat plate was introduced.

Particular attention was also devoted to the definition of a simple and easily reproducible numerical set-up.
The configuration was intentionally designed around standard and well-controlled boundary conditions, including adiabatic no-slip walls, periodicity in the spanwise direction, laminar stagnation conditions at the inlet, and a pressure condition at the outlet.
The inlet and outlet boundaries were positioned sufficiently far from the flow region of interest (25 chord lengths upstream and downstream of the bump, respectively) in order to minimise their influence on the flow development.
Moreover, a marked mesh coarsening was introduced to promote the numerical dissipation of pressure waves before they reach the inlet and outlet boundaries, thereby limiting reflection effects without the need for more elaborate treatments such as non-reflecting boundary conditions or numerical sponge layers.
In order to minimise confinement effects, the upper boundary of the computational domain was treated as a symmetry plane and positioned sufficiently far from the wall (100 chord lengths).
This choice differs from classical experimentally based configurations, where wind-tunnel walls may induce blockage effects and require the resolution of additional boundary layers along the tunnel walls.

The flow operating conditions were selected consistently with the objective of preserving the main interaction features of the Bachalo--Johnson configuration while maintaining a computational setup suitable for long-time scale-resolving simulations.
Initial computations performed using the Mach number of the axisymmetric configuration ($\Mach = 0.875$) showed that the stronger flow acceleration generated by the planar geometry produced a stronger shock located further downstream.
Therefore, a sensitivity analysis was conducted in order to recover both the shock strength and its streamwise location by matching the wall-pressure peak position reported in~\cite{UzunMalik2019}.
As a result, the freestream Mach number was reduced to $\Mach = \num{0.840}$.
The Reynolds number was also reduced from the values commonly adopted in experimental transonic bump studies to $\Reynolds_{C} = \num{400000}$, based on bump chord and freestream velocity.
This choice was motivated by the need to preserve the relevant flow physics while keeping the computational cost of the scale-resolving simulation feasible.

\section{Detailed geometrical definition}
\label{app:geometry}

The ROSAS transonic bump geometry is obtained through the extrusion, along the spanwise direction, of a specifically designed two-dimensional body profile.
The upstream portion of the profile features a sharp triangular leading-edge geometry followed by a small backward rounded step.
The step is connected to the transonic bump through a flat-plate section and a fillet, ensuring smooth geometrical continuity.
The curvilinear bump is inspired by the original Bachalo--Johnson configuration, with slight modifications of the original geometrical parameters introduced in order to obtain exact rational values for the characteristic dimensions of the profile.
Downstream of the bump, the flat-plate section is vertically offset with respect to the upstream plate.

\begin{figure}[t]
    \centering
    \includegraphics[width=\textwidth, trim=0 10mm 0 5mm, clip]{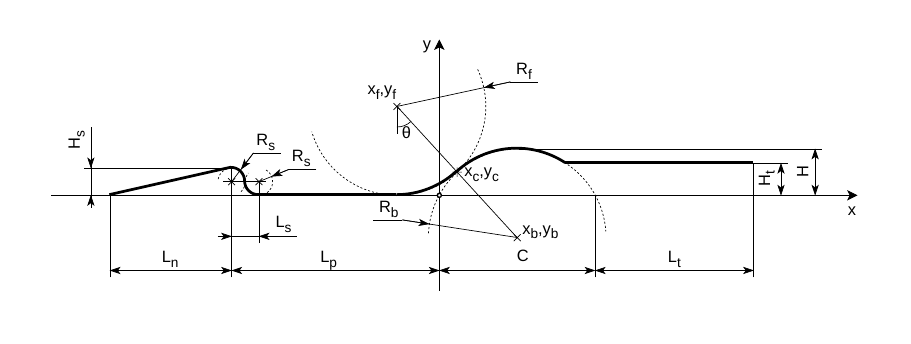}
    \caption{Detailed geometrical definition of the proposed transonic bump configuration. The corresponding geometrical parameters are reported in Table~\ref{tab:geometry_parameters}. The geometry is not drawn to scale.}
    \label{fig:geometry}
\end{figure}

The complete geometrical definition of the proposed body profile is reported in Fig.~\ref{fig:geometry}, while the corresponding geometrical parameters are summarized in Table~\ref{tab:geometry_parameters}.

\begin{table}[t]
\centering
\caption{Geometrical parameters defining the proposed test case configuration.}
\label{tab:geometry_parameters}
\begin{tabular}{lccc}
\hline
\multirow{2}{*}{Parameter} &
\multirow{2}{*}{Symbol} &
Dimensionless & Dimensional \\
& & value & value \\
\hline
Bump chord & $C$ & $1\,C$ & $27.267\,\mathrm{mm}$ \\
Nose length & $L_n$ & $1\,C$ & $27.267\,\mathrm{mm}$ \\
Plate length & $L_p$ & $2\,C$ & $54.534\,\mathrm{mm}$ \\
Tail length & $L_t$ & $2\,C$ & $54.534\,\mathrm{mm}$ \\
Step length & $L_s$ & $0.0125\,C$ & $0.340838\,\mathrm{mm}$ \\
Bump height & $H$ & $0.1\,C$ & $2.7267\,\mathrm{mm}$ \\
Downstream plate offset & $H_t$ & $0.06\,C$ & $1.63602\,\mathrm{mm}$ \\
Step height & $H_s$ & $0.0125\,C$ & $0.340838\,\mathrm{mm}$ \\
Bump-circle radius & $R_b$ & $1.3\,C$ & $35.4471\,\mathrm{mm}$ \\
Step radius & $R_s$ & $0.00625\,C$ & $0.170419\,\mathrm{mm}$ \\
Fillet radius & $R_f$ & $1.2\,C$ & $32.7204\,\mathrm{mm}$ \\
Bump-center $x$ coordinate & $x_b$ & $+0.5\,C$ & $+13.6335\,\mathrm{mm}$ \\
Bump-center $y$ coordinate & $y_b$ & $-1.2\,C$ & $-32.7204\,\mathrm{mm}$ \\
Fillet-center $x$ coordinate & $x_f$ & $-0.2\,C$ & $-5.4534\,\mathrm{mm}$ \\
Fillet-center $y$ coordinate & $y_f$ & $+1.2\,C$ & $+32.7204\,\mathrm{mm}$ \\
Connection-point $x$ coordinate & $x_c$ & $+0.136\,C$ & $+3.708312\,\mathrm{mm}$ \\
Connection-point $y$ coordinate & $y_c$ & $+0.048\,C$ & $+1.308816\,\mathrm{mm}$ \\
Fillet angle & $\theta$ & $\arctan(7/24)$ & $-\,$ \\
\hline
\end{tabular}
\end{table}

\clearpage

\section*{Data availability}
The post-processed numerical data supporting the results of this study
are openly available in Zenodo at
\url{https://doi.org/10.5281/zenodo.23587482}.

\section*{Acknowledgment}

Authors acknowledge the ROSAS ``RObust simulation Systems exploiting
AI-based turbulence models and high-fidelity algorithms'' Horizon Europe
project (GA 101138319). The authors also acknowledge the EuroHPC Joint
Undertaking for awarding access to the MareNostrum~5 supercomputer,
hosted by the Barcelona Supercomputing Center (BSC, Spain), through a
EuroHPC Regular Access call (project EHPC-REG-2025R02-280), and
thankfully acknowledge the computer resources and technical support
provided by BSC (RES-IM-2025-2-0013 and RES-IM-2025-3-0007). Finally, the authors gratefully acknowledge the Universidad Politécnica de Madrid (www.upm.es) for providing computing resources on Magerit Supercomputer.
\vspace{6pt}

\noindent 
\begin{tabular}{@{} m{0.6\linewidth} @{\hspace{5pt}} m{0.395\linewidth} @{}}
    \footnotesize 
    Funded by the European Union. Views and opinions expressed are, however, those of the author(s) only and do not necessarily reflect those of the European Union. Neither the European Union nor the granting authority can be held responsible for them. 
    & 
    \includegraphics[width=\linewidth]{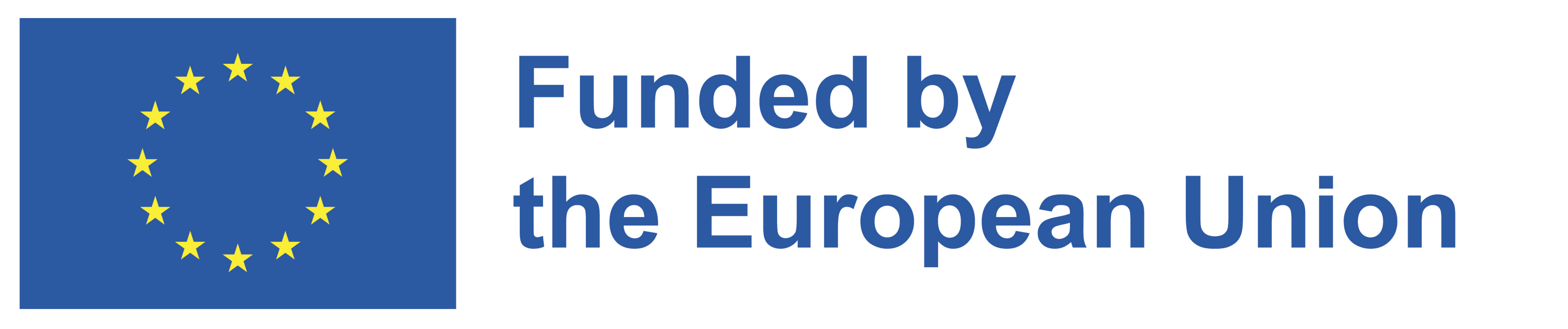}
\end{tabular}

\section*{Declaration of generative AI and AI-assisted technologies in the manuscript preparation process}

During the preparation of this manuscript, the authors used ChatGPT (OpenAI) only for English language editing and grammar checking. After using this tool, the authors reviewed and edited the content as needed and assume full responsibility for the content of the published article.

\end{document}